\documentclass[10pt,journal]{IEEEtran}

\usepackage{graphicx}
\usepackage{amsmath}
\usepackage[utf8]{inputenc} 
\usepackage[T1]{fontenc}    
\usepackage{wrapfig}
\usepackage{subfigure}     
\usepackage{amsmath}
\usepackage{graphicx}
\usepackage{hyperref}       
\usepackage{url}            
\usepackage{booktabs}       
\usepackage{amsfonts}       
\usepackage{amssymb}        
\usepackage{nicefrac}       
\usepackage{microtype}      
\usepackage{xcolor}         
\usepackage{bm}
\usepackage{textcomp}
\usepackage{cite}
\usepackage{listings}
\usepackage{xcolor}
\usepackage{float}
\usepackage{multirow}
\usepackage{algorithm}
\usepackage{algpseudocode}

\begin{document}

\markboth{IEEE Transactions on Mobile Computing,~Vol.~XX, No.~X, Month~202X}
{Su \MakeLowercase{\textit{et al.}}: GenNet: A Generative AI-Driven Mobile Network Simulator for Multi-Objective Network Optimization with RL}

\title{Joint MEC Offloading and Traffic Signal Control via LLM-enhanced Hierarchical DRL}

\author{%
    Rui~Wang,
    Chenhua~Sun,
    Tong~Li,
    Guangteng~Fan,
    Zhu~Xiao,
    Zhuo~Tang,
    Kenli~Li
    \thanks{R. Wang, T. Li, Z. Xiao, Z. Tang, K. Li are with the College of Computer Science and Electronic Engineering, Hunan University, Changsha 410082, China.~(e-mail: ~\{wray; tliay; zhxiao; ztang; lkl\}@hnu.edu.cn.)}
    \thanks{C.~Sun is with the 54th Research Institute of China Electronics Technology Group Corporation, Shijiazhuang 050080, China.~(e-mail: sun\_chenhua@sina.com).}
    \thanks{G. Fan is with the Chinese Academy of Military Science, Beijing 100071, China~
(e-mail: fanguangteng@163.com).}
}

\maketitle

\begin{abstract}
\textcolor{black}{The rapid growth of computation-intensive vehicular applications poses increasing challenges to Mobile Edge Computing (MEC), while high mobility and incomplete resource information hinder the effective utilization of vehicular computing resources. We propose JO-LEHD, an LLM-enhanced hierarchical deep reinforcement learning framework for the joint optimization of Traffic Signal Control (TSC) and MEC offloading. JO-LEHD coordinates traffic regulation and task offloading across heterogeneous timescales to actively reshape vehicular computing opportunities. It further employs LLM-enhanced observation to infer latent computing resources from non-sensitive contextual information and a conditional diffusion policy to generate fine-grained offloading decisions. Extensive evaluations show that JO-LEHD achieves $7.89$~s average vehicle waiting time and $7.71$~s task offloading latency, improving the composite score by $49.44\%$ over the reference baseline. Ablation and sensitivity results further demonstrate its robustness under varying workloads, computing capacities, and resource observability.}
\end{abstract}

\begin{IEEEkeywords}
Task offloading, Traffic Signal Control, Hierarchical Reinforcement Learning, Large Language Model, Generative AI.
\end{IEEEkeywords}

\section{Introduction}

The exponential growth in computational demand, driven by resource-intensive applications such as autonomous driving, large language models (LLMs), and augmented reality, has placed unprecedented pressure on mobile edge computing (MEC) infrastructure~\cite{jiang2025collaborative, xu2021edge}. To address this challenge, MEC offloading has emerged as an effective way to redistribute workloads and optimize resource utilization~\cite{qin2023joint, 11398367, liu2026joint}. These frameworks orchestrate network and computing resources by offloading tasks from roadside units (RSUs) to nearby vehicles, balancing task-completion latency against available vehicular computing capacity. However, high-speed mobility remains a critical bottleneck, as rapid vehicle movement across RSU coverage areas can cause unstable communication links, excessive handover overhead, and potential data loss.

\begin{figure}[tb] 
    \centering
    \vspace{-2mm}
    \includegraphics[width = \linewidth]{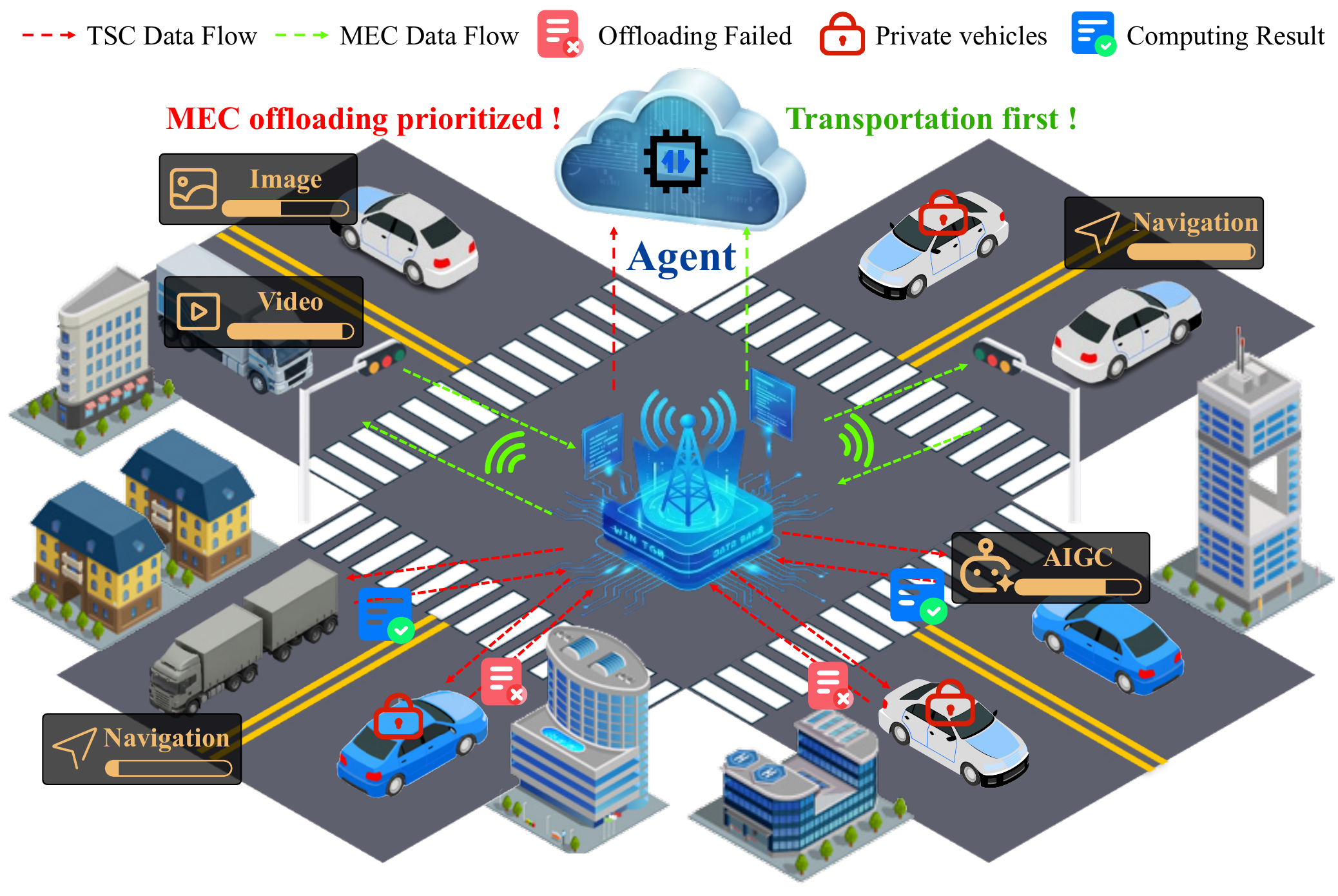}
    \vspace{-2mm}
    \caption{Illustration of the joint TSC and MEC offloading optimization scenario. The central agent coordinates physical traffic flows (red dashed lines) and cyber data streams (green dashed lines). By dynamically adjusting signal phases, the agent balances two objectives: it can extend vehicle dwell times to facilitate MEC offloading and form localized computing clusters, or prioritize traffic mobility to improve transportation efficiency. This adaptive coordination transforms otherwise idle onboard computing resources into an accessible edge-computing pool.}
    \label{fig:scenario}
    \vspace{-2mm}
    \end{figure} 
    
In this paper, we propose a framework that jointly optimizes traffic signal control (TSC) and MEC offloading to address the aforementioned challenges. Fig.~\ref{fig:scenario} illustrates the proposed scenario, in which a central agent coordinates physical traffic flows and cyber data streams. In urban environments, TSC serves purposes beyond conventional traffic-flow management~\cite{11077754, karbasi2025joint}; it can also regulate vehicle dwell times at intersections, thereby facilitating the formation of stable, localized ``computing clusters.'' For example, by strategically adjusting signal phases, TSC can promote vehicle aggregation and transform otherwise idle onboard computing resources into a dynamic, high-capacity pool for processing delay-sensitive tasks. By enabling a flexible trade-off between mobility efficiency and computing capacity, this integrated approach provides a robust foundation for next-generation mobile edge computing systems.

\textcolor{black}{Despite its promise, joint TSC-MEC optimization presents three key challenges. $\bm{i)}$ \textbf{Cross-Timescale Mobility--Computation Interdependence:} Vehicular resource availability depends on stochastic traffic dynamics and signal control. Signal control affects vehicle dwell times, communication windows, departure risks, and the available computing pool, while workload demands should guide the trade-off between traffic flow and resource retention. Because signal control has delayed, persistent effects while offloading decisions must adapt rapidly, coordinating them complicates state representation and cross-timescale credit assignment. $\bm{ii)}$~\textbf{High-Dimensional Decisions over Dynamic Candidate Sets:} Joint TSC-MEC control must optimize discrete signal phases and offloading decisions across local and neighboring MEC servers, vehicles, and the cloud. Vehicular offloading also requires selecting a serving vehicle subject to communication, mobility, capacity, and deadline constraints. Because vehicles continually enter and leave the communication range, the feasible candidate set changes over time, creating a combinatorial, state-dependent decision space that deterministic actors and simple stochastic policies struggle to explore while satisfying coupled constraints. $\bm{iii)}$~\textbf{Privacy-Constrained Partial Observability of Vehicular Resources:} Vehicular offloading requires knowledge of vehicle-side computing capacity, resource occupancy, and service availability. However, privacy protection and limited signaling may conceal, coarsen, delay, or corrupt this information, leaving the controller with partial and noisy observations. This uncertainty impairs latency estimation, departure-risk assessment, and vehicle selection, requiring the controller to infer latent resource states from privacy-preserving context and account for inference uncertainty in subsequent decisions.}

\textcolor{black}{In this paper, we propose \underline{J}oint \underline{O}ptimization via \underline{L}LM-\underline{E}nhanced \underline{H}ierarchical \underline{D}RL (\underline{JO-LEHD}), a framework for privacy-aware joint TSC and MEC offloading. JO-LEHD comprises three tightly coupled components: a heterogeneous joint optimization mechanism, a diffusion-based DRL network, and an LLM-enhanced environmental observation module. First, the joint optimization mechanism integrates traffic dynamics and computation queues into a unified environment, coordinating signal control and offloading decisions across heterogeneous timescales. Signal actions reshape vehicular resource availability, while computing demands inform traffic regulation, enabling an adaptive balance between mobility efficiency and temporary resource retention. Second, the diffusion-based DRL network addresses the high-dimensional decision space arising from multiple offloading modes and dynamic vehicular candidates. Conditioned on the observed state, its actor progressively transforms Gaussian noise into fine-grained offloading decisions through reverse denoising, improving exploration of diverse, high-utility solutions. Third, the LLM-enhanced environmental observation module mitigates partial observability caused by privacy-protected and incomplete vehicle-side information. It infers decision-relevant latent resource states from sparse, heterogeneous, and non-sensitive contextual observations, quantifies estimation uncertainty, and incorporates confidence-aware estimates into the decision state. Together, these components enable reliable joint TSC-MEC optimization under multi-timescale dynamics, complex decision spaces, and incomplete observations.}

\textcolor{black}{Part of this work was presented in our IWQoS 2026 conference paper~\cite{11661109}. This article extends that work by considering privacy-constrained partial observability of vehicular computing resources. Specifically, we reformulate the decision problem as a partially observable setting in Section~\ref{System} and augment the low-level state and vehicular candidate representations with inferred computing capabilities and confidence estimates in Sections~\ref{sec:state_construction} and~\ref{sec:joint_action}. We also introduce an LLM-enhanced environmental observation module that constructs privacy-preserving context and infers latent resource states with uncertainty quantification, as detailed in Sections~\ref{sec:privacy_context} and~\ref{sec:latent_inference}. We incorporate the resulting enhanced state into the diffusion-based offloading policy in Section~\ref{sec:conditional_diffusion}. Furthermore, we substantially expand the evaluation to include overall performance comparisons, component-wise ablation and convergence analyses, robustness tests under varying observation and resource conditions, and spatial visualizations of effective vehicular computing resources in Sections~\ref{sec:overall_performance}--\ref{sec:sensitivity_visualization}. Finally, Section~\ref{Related} extends the related-work discussion to cover generative RL and LLM-assisted decision-making under partial observability.}

Our contributions can be summarized as follows:

$\bullet$ We investigate privacy-aware joint TSC and MEC offloading under partial observability of vehicular resources. To the best of our knowledge, this is the first multi-timescale framework to couple active traffic regulation with computation offloading. Signal control reshapes vehicular resource availability, while computing demands guide traffic regulation. By relaxing the full-observability assumption, this formulation enables coordinated mobility and computation management using incomplete vehicle-side information.

$\bullet$ We propose JO-LEHD, an LLM-enhanced hierarchical generative framework for joint TSC and MEC offloading. JO-LEHD comprises three components: 1) a heterogeneous joint optimization mechanism that coordinates coarse-grained signal control and fine-grained offloading decisions using traffic states, workloads, and vehicle-departure risks; 2) an LLM-enhanced observation module that infers latent resource states and confidence estimates from sparse, privacy-preserving context; and 3) a conditional diffusion actor that generates fine-grained offloading decisions through reverse denoising, effectively exploring the combinatorial decision space over dynamic vehicular candidates.

$\bullet$ We evaluate JO-LEHD against conventional, generative, and multi-agent DRL baselines on an integrated simulator of microscopic traffic, MEC processing, and privacy-constrained vehicular observations. Ablation and sensitivity studies assess joint TSC-MEC coordination, diffusion-based decision generation, and LLM-enhanced observation under varying traffic, workload, resource-capacity, and observability conditions. JO-LEHD achieves an average vehicle waiting time of $7.89$~s and offloading latency of $7.71$~s, improving the composite score by $49.44\%$ while reducing these metrics by $7.39\%$ and $91.49\%$, respectively, relative to the reference baseline. JO-LEHD also maintains high utility across diverse conditions, demonstrating robustness to incomplete vehicular resource information.

This paper is structured as follows. We begin by presenting preliminary studies in Sec.~\ref{Preliminaries}. Next, we introduce our system model and illustrate the overview of our problem in Sec.~\ref{System}. Following our methodology in Sec.~\ref{Meth}, we present the evaluation and validation of our method in Sec.~\ref{Eva}. Finally, after discussing important related work in Sec.~\ref{Related}, we conclude our paper in Sec.~\ref{Conclu}.


\section{Preliminaries} \label{Preliminaries}

In this section, we provide the theoretical background and motivate the necessity of our proposed framework. We discuss the coupling effect between TSC and MEC and the fundamentals of Reinforcement Learning (RL).

\begin{figure}[tb] 
\centering
\vspace{-2mm}
\includegraphics[width = \linewidth]{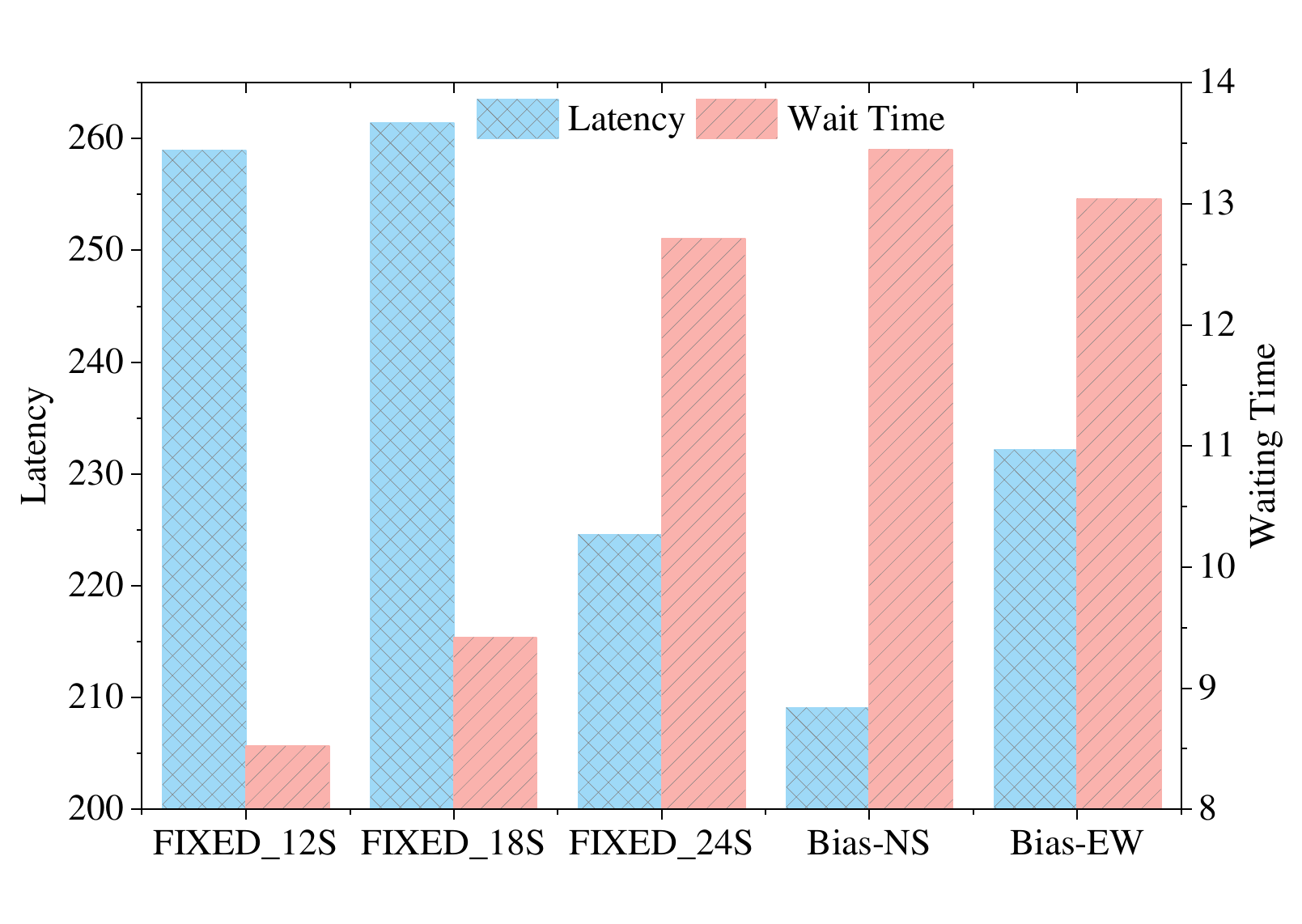}
\vspace{-2mm}
\caption{Impact of five distinct TSC strategies on the trade-off between MEC offloading latency and vehicle waiting time. The significant performance volatility across different fixed and biased presets (e.g., high latency in FIXED\underline{ }12S vs. high congestion in Bias-NS) underscores the necessity for an adaptive framework that can dynamically balance these coupled metrics.}
\label{fig:preliminary}
\vspace{-2mm}
\end{figure} 

\subsection{TSC Impact on MEC Offloading} 
To empirically demonstrate the coupling effect of TSC on MEC, we conducted a preliminary experiment using the greedy offloading algorithm under five distinct signal presets, as shown in Fig.~\ref{fig:preliminary}.
Specifically, we configured three fixed-timing strategies (FIXED\underline{ }12S, FIXED\underline{ }18S, FIXED\underline{ }24S) with phase switching intervals of 12s, 18s, and 24s, respectively, alongside two directional-bias strategies (Bias-NS, Bias-EW) that allocate asymmetric green light durations (i.e., 24s for the priority direction and 12s for the secondary) to favor North-South or East-West flows. 
The results reveal a significant performance trade-off between transportation efficiency and computational reliability: while FIXED\underline{ }12S minimizes vehicle waiting time by rapidly clearing traffic, it incurs high offloading latency due to insufficient dwell time for stable connectivity; conversely, Bias-NS yields the lowest latency by retaining vehicles to form stable computing clusters, yet this comes at the cost of the highest traffic delays. Such drastic volatility confirms that static or simple rule-based TSC fails to balance these conflicting objectives, thereby necessitating a dynamic joint optimization approach.

\subsection{Reinforcement Learning}
\label{sec:rl_preliminaries}
RL provides a principled framework for sequential decision-making in stochastic environments, which is commonly formulated as a Markov Decision Process (MDP)~\cite{11269671, huang2023safe, su2025jointly}. An MDP is defined by the tuple $\langle \mathcal{S}, \mathcal{A}, \mathcal{P}, \mathcal{R}, \gamma \rangle$, where $\mathcal{S}$ and $\mathcal{A}$ denote the state and action spaces, $\mathcal{P}$ characterizes the state-transition dynamics, $\mathcal{R}$ specifies the reward function, and $\gamma$ is the discount factor. At each decision step, the agent observes the current state $s_t \in \mathcal{S}$, selects an action $a_t \in \mathcal{A}$ according to a policy $\pi(a_t|s_t)$, and receives a reward $r_t$. The objective is to maximize the expected cumulative discounted reward. Modern deep RL algorithms, such as Proximal Policy Optimization (PPO)~\cite{li2023carbon, li2023artificial} and Soft Actor-Critic (SAC)~\cite{haarnoja2018soft, huang2026l2s, liu2024coverage}, use neural approximators to learn effective policies in complex, high-dimensional decision spaces.

The conventional MDP formulation assumes that the underlying system state is fully observable. In practical vehicular networks, however, vehicle-side resource attributes may be unavailable, coarsened, or delayed because of privacy protection and signaling limitations. The resulting decision process is therefore more appropriately characterized as a Partially Observable Markov Decision Process (POMDP), represented by $\langle \mathcal{S}, \mathcal{A}, \mathcal{P}, \mathcal{R}, \Omega, \mathcal{O}, \gamma \rangle$, where $\Omega$ denotes the observation space and $\mathcal{O}$ characterizes the observation process. Instead of directly accessing the latent state $s_t$, the controller receives an incomplete observation $o_t \in \Omega$ and must recover decision-relevant information from the available observations before selecting subsequent control actions. 

\begin{figure}[tb] 
\centering
\vspace{-2mm}
\includegraphics[width = 0.8\linewidth]{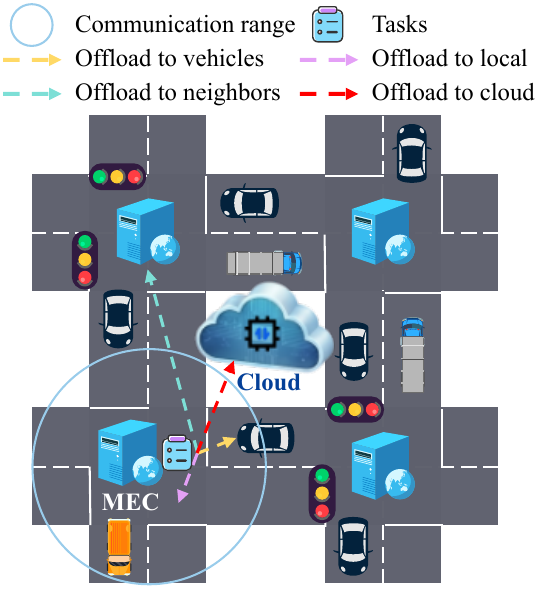}
\caption{Illustration of the proposed hierarchical MEC system model deployed in a multi-intersection urban grid. Each intersection is equipped with an MEC server to coordinate traffic signals and computing tasks. The framework supports dynamic workload distribution among local servers, neighboring intersections, idle vehicles, and the remote cloud to balance computational loads under varying traffic conditions.}
\label{fig:system}
\vspace{-2mm}
\end{figure} 

\section{System Model}\label{System}
As illustrated in Fig. \ref{fig:system}, we consider a grid-based urban network with $N$ intersections $\mathcal{I}$, where orthogonal roads of length $L$ support bi-directional traffic. We formulate the TSC and MEC models to enable the joint optimization of traffic flow and computational resource allocation.

\subsection{TSC Model}
Each intersection $i \in \mathcal{I}$ is controlled by a binary traffic signal $p_i(n) \in \{0, 1\}$ (0 for NS green, 1 for EW green). To ensure stability, phase switching $a^{tsc}_i(n)$ is constrained by a minimum duration $\tau_{min}$:
\begin{equation}
p_i(n+1) =
\begin{cases}
a^{tsc}_i(n), & \text{if } \tau_i(n) \ge \tau_{\min} \\
p_i(n), & \text{otherwise}
\end{cases}
\end{equation}

Vehicles arrive stochastically with target speeds $v_k^{target}$ and decelerate to a stop if the approaching signal is red. The primary TSC goal is to minimize the network-wide average waiting time. Let $\mathcal{K}$ be the set of vehicles and $W_k$ be the cumulative waiting time for vehicle $k$. The objective is formulated as:
\begin{equation}
\min_{\pi_{tsc}} J_{tsc} = \mathbb{E} \left[ \frac{1}{|\mathcal{K}|} \sum_{k \in \mathcal{K}} W_k \right].
\end{equation}

\subsection{MEC Offloading Model}
Each intersection hosts an MEC server of capacity $F_{mec}$ and range $R_{comm}$. Computation task $j$, characterized by a tuple $\langle D_j, \rho_j \rangle$ (data size and intensity), is generated via a density-dependent process. To minimize latency, the system selects an offloading mode $m \in \{loc, nei, veh, cld\}$ for each task.

\textit{Local Computing:} Processed at the current server $i$. Latency includes queuing $T_{j, i}^{wait}$ and execution:
\begin{equation}
T_{j}^{loc} = T_{j, i}^{wait} + \frac{D_j \rho_j}{F_{mec}}.
\end{equation}

\textit{Neighbor Offloading:} Forwarded via wired backhaul $R_{back}$ to an adjacent server $n$. Latency includes transmission, neighbor queuing $T_{j, n}^{wait}$, and execution:
\begin{equation}
T_{j}^{nei} = \frac{D_j}{R_{back}} + T_{j, n}^{wait} + \frac{D_j \rho_j}{F_{mec}}.
\end{equation}

\textit{Vehicular Offloading:} Offloaded via the wireless downlink $R_{down}$ to a candidate vehicle $k$ with available computing capacity $f_k^{ava}(n)$. The latency involves transmission and computation:
\begin{equation}
T_{j}^{veh}
=
\frac{D_j}{R_{down}}
+
\frac{D_j \rho_j}{f_k^{ava}(n)}.
\end{equation}

Due to privacy constraints and limited signaling, the instantaneous available computing capacity $f_k^{ava}(n)$ may not always be directly observable. We characterize the resulting partial observability by $p_{\mathrm{obs}}\in[0,1]$, which denotes the probability that the vehicle-side resource state $f_k^{ava}(n)$ is directly available to the controller.

\textit{Cloud Offloading:} This mode serves as a fallback mechanism triggered when a vehicle exits the communication range before task completion (e.g., accelerating during a green phase), severing the V2I link. Consequently, the task is migrated to the remote cloud, incurring a fixed round-trip penalty $\tau_{cloud}$ added to the elapsed time $T_{elapsed}$:
\begin{equation}
T_{j}^{fail} = T_{elapsed} + \tau_{cloud}.
\end{equation}

Consequently, the MEC objective is to minimize the average latency for all tasks $\mathcal{J}$:
\begin{equation}
\min_{\pi_{off}} J_{offload} = \frac{1}{|\mathcal{J}|} \sum_{j \in \mathcal{J}} T_{j}^{mode},
\end{equation}
where $T_{j}^{mode}$ is the latency of the selected strategy.


\begin{figure*}[tb]
\vspace{-2mm}
\centering
\includegraphics[width=0.96\textwidth]{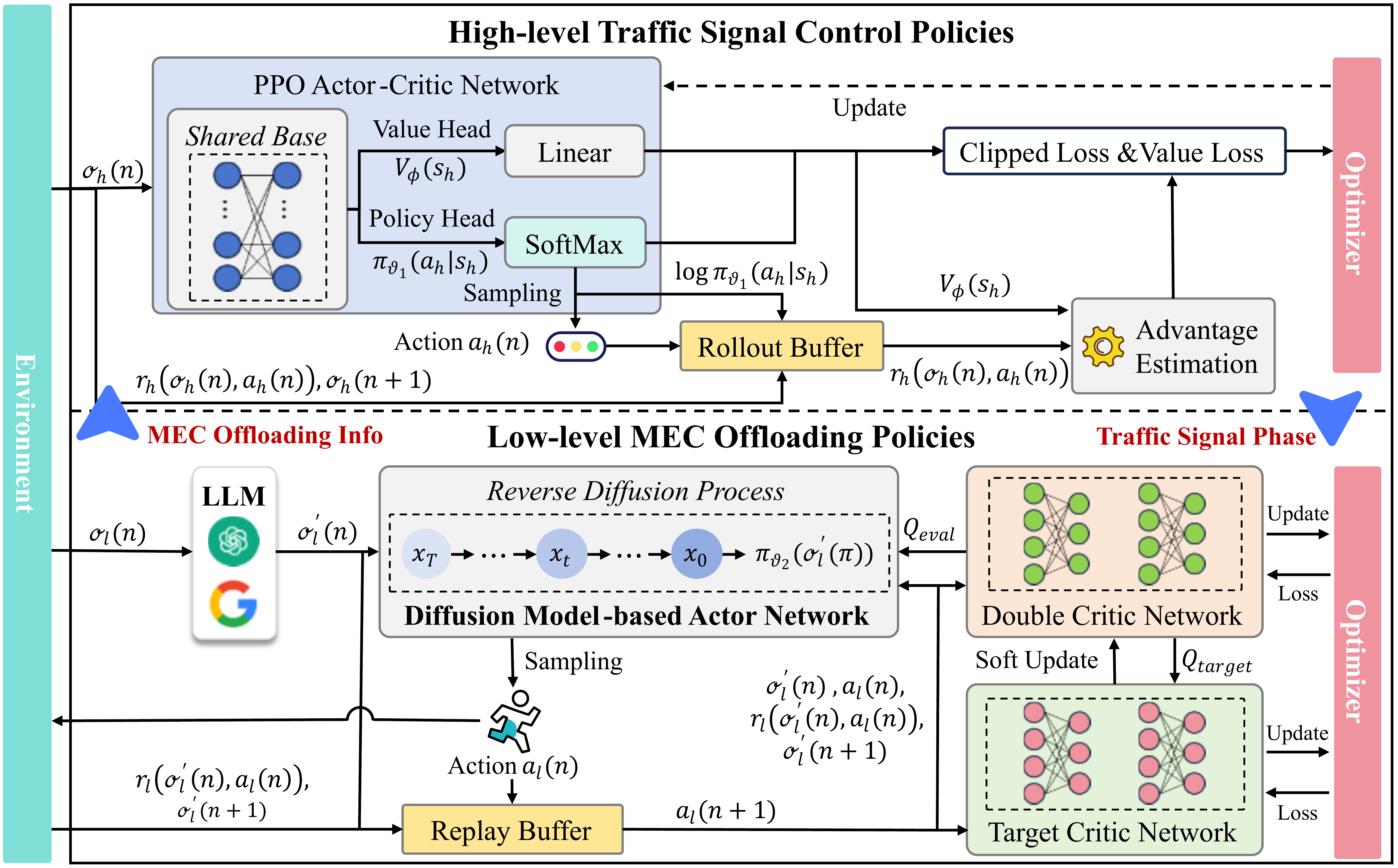}
\vspace{-2mm}
\caption{The overall architecture of the proposed JO-LEHD framework, which consists of the heterogeneous joint optimization framework, the LLM-enhanced environmental observation module, and the diffusion-based DRL network.}
\label{fig:framework}
\vspace{-2mm}
\end{figure*}

\section{Methodology} 
\label{Meth}
In this section, we describe the proposed JO-LEHD framework, which jointly coordinates TSC and MEC offloading. As illustrated in Fig.~\ref{fig:framework}, JO-LEHD addresses three key challenges: conflicting optimization objectives, partial environmental observability, and a high-dimensional action space. The framework comprises three core components: \textit{LLM-Enhanced Environmental Observation Module}, which leverages the semantic reasoning capabilities of large language models to infer latent states from sparse observations; \textit{Heterogeneous Joint Optimization Mechanism}, which integrates the distinct dynamics of mobility and computation into a unified control environment; and \textit{Diffusion-Based DRL Network}, which employs a conditional diffusion model to generate effective joint policies in a complex combinatorial action space. The following subsections describe these components in detail.

\subsection{Joint Optimization Mechanism}

Jointly optimizing TSC and MEC offloading is challenging because traffic evolution and computing-service dynamics arise from distinct physical processes and operate on different time scales. Traffic signal decisions affect vehicle residence times, communication opportunities, and the availability of transient vehicular computing resources. Conversely, computational demand and task urgency influence whether vehicles should be released or temporarily retained to provide computing services. To capture this bidirectional coupling, we develop a heterogeneous joint optimization mechanism that integrates traffic and computation states within a unified decision-making environment. Specifically, the mechanism uses a hierarchical control structure: a high-level policy regulates traffic signal phases on a coarse timescale, while a low-level policy makes computation-offloading decisions on a finer timescale. Coordination between these two control layers enables joint optimization of traffic regulation and resource allocation, rather than treating them as independent processes.

\subsubsection{Heterogeneous Observation and State Construction}
\label{sec:state_construction}
The proposed framework characterizes the joint TSC-MEC environment using heterogeneous observations from both the traffic and computing domains. Unlike conventional MEC systems that treat mobility as an external factor, our formulation models vehicle availability as an endogenous outcome of traffic control decisions. Accordingly, the state representation explicitly captures the dynamic interactions among signal phases, traffic conditions, and computing opportunities.

For the high-level traffic signal controller, the observation at decision step $n$ is defined as
\begin{equation}
s_h(n) =
\left\{
\mathbf{q}(n),
\mathbf{l}(n),
\mathbf{r}(n),
\boldsymbol{\psi}(n)
\right\},
\end{equation}
where $\mathbf{q}(n)$ denotes the queue lengths of the incoming lanes, $\mathbf{l}(n)$ represents lane occupancy, $\mathbf{r}(n)$ describes the spatial distribution of vehicles, and $\boldsymbol{\psi}(n)$ denotes the current traffic signal phases. Together, these variables characterize the instantaneous traffic conditions and provide the information required for phase-level control.

For the low-level MEC controller, the observation captures computational demand and resource availability shaped by traffic evolution. Specifically, the low-level observation at decision step $n$ is defined as
\begin{equation}
s_l(n) =
\left\{
\mathbf{g}(n),
\boldsymbol{\psi}(n),
\mathcal{V}(n)
\right\},
\end{equation}
where $\mathbf{g}(n)$ denotes the global MEC state, including task-arrival information and edge-server queue states; $\boldsymbol{\psi}(n)$ represents the current traffic signal phases determined by the high-level controller; and $\mathcal{V}(n)$ denotes the set of candidate vehicular computing resources.

For each candidate vehicle $k \in \mathcal{K}(n)$, the resource-related feature vector is defined as
\begin{equation}
\mathbf{v}_k(n) =
\left[
d_k(n),
v_k(n),
\hat{f}_k^{\mathrm{ava}}(n),
q_k(n)
\right],
\end{equation}
where $d_k(n)$ and $v_k(n)$ denote the vehicle's relative distance and velocity with respect to the MEC server, respectively. Unlike the conference version, which assumes vehicular computing capacity is directly observable, the extended framework accounts for the practical constraint that private vehicles' computing resources may be inaccessible. Accordingly, $\hat{f}_k^{\mathrm{ava}}(n)$ denotes the available computing capacity estimated from privacy-preserving contextual information, and $q_k(n)$ represents the corresponding inference confidence. The LLM-enhanced environmental observation module describes how these latent resource attributes are constructed.

By integrating traffic observations, computation states, and confidence-aware latent resource information, the heterogeneous state representation lets the controller capture coupled mobility-computation dynamics without relying on the unrealistic assumption of full resource observability.

\subsubsection{Joint Action Space}
\label{sec:joint_action}
Jointly optimizing TSC and MEC offloading involves heterogeneous control decisions that differ in structure and operate on distinct temporal scales. Specifically, traffic signal control shapes vehicle mobility at intersections, whereas MEC offloading determines appropriate task-execution strategies based on the resulting resource availability. Accordingly, we formulate a hierarchical hybrid action space comprising high-level traffic control actions and low-level computation-offloading actions.

At the high level, the traffic signal controller determines the phase configuration of each intersection. For intersection $i \in \mathcal{I}$, the signal control action is defined as
\begin{equation}
a_i^{\mathrm{tsc}}(n) \in \{0,1\},
\end{equation}
where $0$ and $1$ correspond to the North--South and East--West green phases, respectively. The global traffic control action at decision step $n$ is then expressed as
\begin{equation}
a_h(n) =
\left\{
a_1^{\mathrm{tsc}}(n),
a_2^{\mathrm{tsc}}(n),
\ldots,
a_N^{\mathrm{tsc}}(n)
\right\}.
\label{eq:high_action}
\end{equation}
This high-level action regulates vehicle movement and thereby indirectly shapes the future availability of vehicular computing resources.

At the low level, the MEC controller makes fine-grained task-execution decisions. For each task $j \in \mathcal{J}$, the offloading action is defined as
\begin{equation}
a_j^{\mathrm{offload}}(n) =
\left[
I_j^{\mathrm{loc}}(n),
I_j^{\mathrm{nei}}(n),
I_j^{\mathrm{veh}}(n),
I_j^{\mathrm{cld}}(n)
\right],
\label{eq:low_action}
\end{equation}
where $I_j^m(n) \in \{0,1\}$ indicates whether task $j$ is assigned to execution mode $m$. Each task must be assigned to exactly one mode:
\begin{equation}
\sum_{m \in \{\mathrm{loc},\mathrm{nei},\mathrm{veh},\mathrm{cld}\}}
I_j^m(n) = 1.
\end{equation}
The complete low-level action at decision step $n$ is therefore represented as
\begin{equation}
a_l(n) =
\left\{
a_1^{\mathrm{offload}}(n),
a_2^{\mathrm{offload}}(n),
\ldots,
a_{|\mathcal{J}|}^{\mathrm{offload}}(n)
\right\}.
\label{eq:low_action_set}
\end{equation}

When the vehicular offloading mode is selected, an additional resource-selection decision is required to choose a serving vehicle from the dynamically varying candidate set $\mathcal{K}(n)$. Unlike conventional MEC systems that assume complete knowledge of vehicle-side computing resources, JO-LEHD selects the serving vehicle based on the LLM-enhanced resource representation $\mathbf{v}_k(n)$.

Consequently, the overall hierarchical action at decision step $n$ is defined as
\begin{equation}
a(n) =
\left\{
a_h(n),
a_l(n)
\right\}.
\end{equation}
This formulation captures the structure of joint TSC-MEC control, in which discrete signal-phase decisions coexist with combinatorial offloading decisions over a dynamically varying set of computing candidates. The resulting action space is heterogeneous and non-convex, motivating a generative, diffusion-based policy to model complex decision distributions, as described in the following section.

\begin{figure}[tb]
    \centering
    \vspace{-2mm}
    \includegraphics[width=0.92\linewidth]{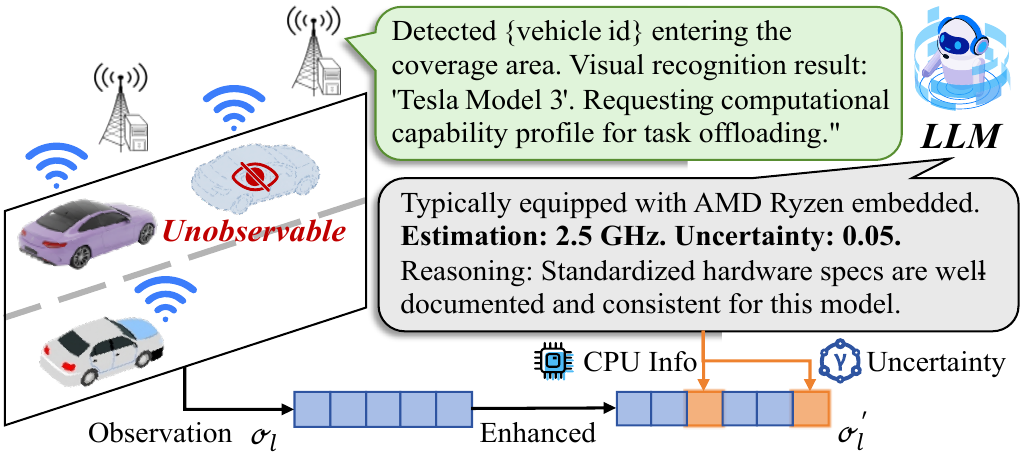}
    \vspace{-2mm}
    \caption{\textcolor{black}{LLM-enhanced latent resource inference under partial observability.}}
    \vspace{-2mm}
    \label{fig:llm}
\end{figure}

\subsection{\textcolor{black}{LLM-Enhanced Environmental Observation}}
\label{sec:llm_observation}
\textcolor{black}{Reliable MEC offloading requires accurate estimates of the computing resources available on candidate vehicles. In practical vehicular networks, however, private vehicles typically do not disclose internal computing information, such as instantaneous processing capacity and resource utilization, because of privacy concerns, heterogeneous participation policies, and signaling-overhead constraints. Consequently, although sensing and communication infrastructure can provide mobility-related information, the controller has only a partial view of the underlying resource state. This partial observability complicates candidate-vehicle evaluation and may undermine the reliability of offloading decisions.}

\textcolor{black}{We introduce an LLM-enhanced environmental observation module that infers latent vehicular resource states from privacy-preserving contextual observations. Rather than requiring vehicles to disclose sensitive computing states, the proposed module uses heterogeneous contextual information available in the environment to construct confidence-aware resource representations. As illustrated in Fig.~\ref{fig:llm}, the module first extracts observable contextual features and then uses an LLM-based inference mechanism to estimate each vehicle's available computing capacity and a corresponding confidence score. The resulting resource representation is incorporated into the low-level MEC observation, supporting reliable offloading decisions under partial observability.}

\textcolor{black}{\subsubsection{Privacy-Preserving Context Construction}
\label{sec:privacy_context}
The objective of context construction is to retain decision-relevant environmental information without directly collecting private vehicle-side resource states. For each candidate vehicle $k \in \mathcal{K}(n)$, the controller obtains non-sensitive contextual information from the environment, including mobility characteristics, historical service behavior, and externally observable vehicle attributes. These features are organized into the following structured context representation:
\begin{equation}
\mathbf{c}_k(n) =
\left\{
\mathbf{m}_k(n),
\mathbf{h}_k(n),
\mathbf{e}_k(n)
\right\},
\end{equation}
where $\mathbf{m}_k(n)$ contains mobility-related information, such as relative position and velocity; $\mathbf{h}_k(n)$ represents historical information about previous computing services; and $\mathbf{e}_k(n)$ contains externally observable contextual attributes.}

\textcolor{black}{
Unlike conventional MEC offloading approaches that assume full observability of vehicle-side computing resources, the proposed framework excludes private resource variables from the observable context. The observation process can therefore be modeled as a privacy-constrained projection from the complete system state onto the accessible context space:
\begin{equation}
\mathbf{o}_k(n) =
\mathcal{P}\left(\mathbf{s}_k(n)\right),
\end{equation}
where $\mathcal{P}(\cdot)$ is the privacy-constrained observation process. Because distinct latent resource states may produce similar observable contexts, directly mapping incomplete observations to deterministic offloading decisions may lead to suboptimal resource selection. This ambiguity motivates inferring latent resource states alongside explicit confidence estimates.
}

\textcolor{black}{\subsubsection{Latent Resource Inference with Uncertainty}
\label{sec:latent_inference}
Given the contextual representation $\mathbf{c}_k(n)$, the LLM-enhanced observation module estimates each candidate vehicle's latent computing capacity. Specifically, the inference process is defined as
\begin{equation}
\left(
\hat{f}_k^{\mathrm{ava}}(n),
q_k(n)
\right)
=
\mathcal{F}_{\mathrm{LLM}}
\left(
\mathbf{c}_k(n)
\right),
\end{equation}
where $\hat{f}_k^{\mathrm{ava}}(n)$ denotes the estimated available computing capacity of vehicle $k$, and $q_k(n)$ represents the confidence associated with this estimate. Unlike directly measured resource information, the inferred capacity is subject to uncertainty arising from incomplete contextual information and heterogeneous vehicle behavior. Accordingly, we retain the confidence score as an explicit feature rather than treating the estimated resource state as fully reliable.}

\textcolor{black}{Based on the inference results, the enhanced vehicle representation is defined as $\mathbf{v}_k(n)$. This representation replaces the unavailable computing-resource attribute with a confidence-aware estimate, enabling the controller to evaluate candidate vehicles under privacy constraints.}

\textcolor{black}{The enhanced low-level MEC state is defined as
\begin{equation}
\tilde{s}_l(n) =
\left\{
\mathbf{g}(n),
\boldsymbol{\psi}(n),
\tilde{\mathcal{V}}(n)
\right\},
\end{equation}
where $\tilde{\mathcal{V}}(n)$ is the set of confidence-aware vehicular resource representations. This enhanced state retains the information required for computation offloading while explicitly accounting for the uncertainty introduced by partial observability. The diffusion-based policy network subsequently uses $\tilde{s}_l(n)$ as a conditioning input to generate reliable offloading decisions.}

\textcolor{black}{\begin{figure}[tb]
    \centering
    \vspace{2mm}
    \includegraphics[width=0.92\linewidth]{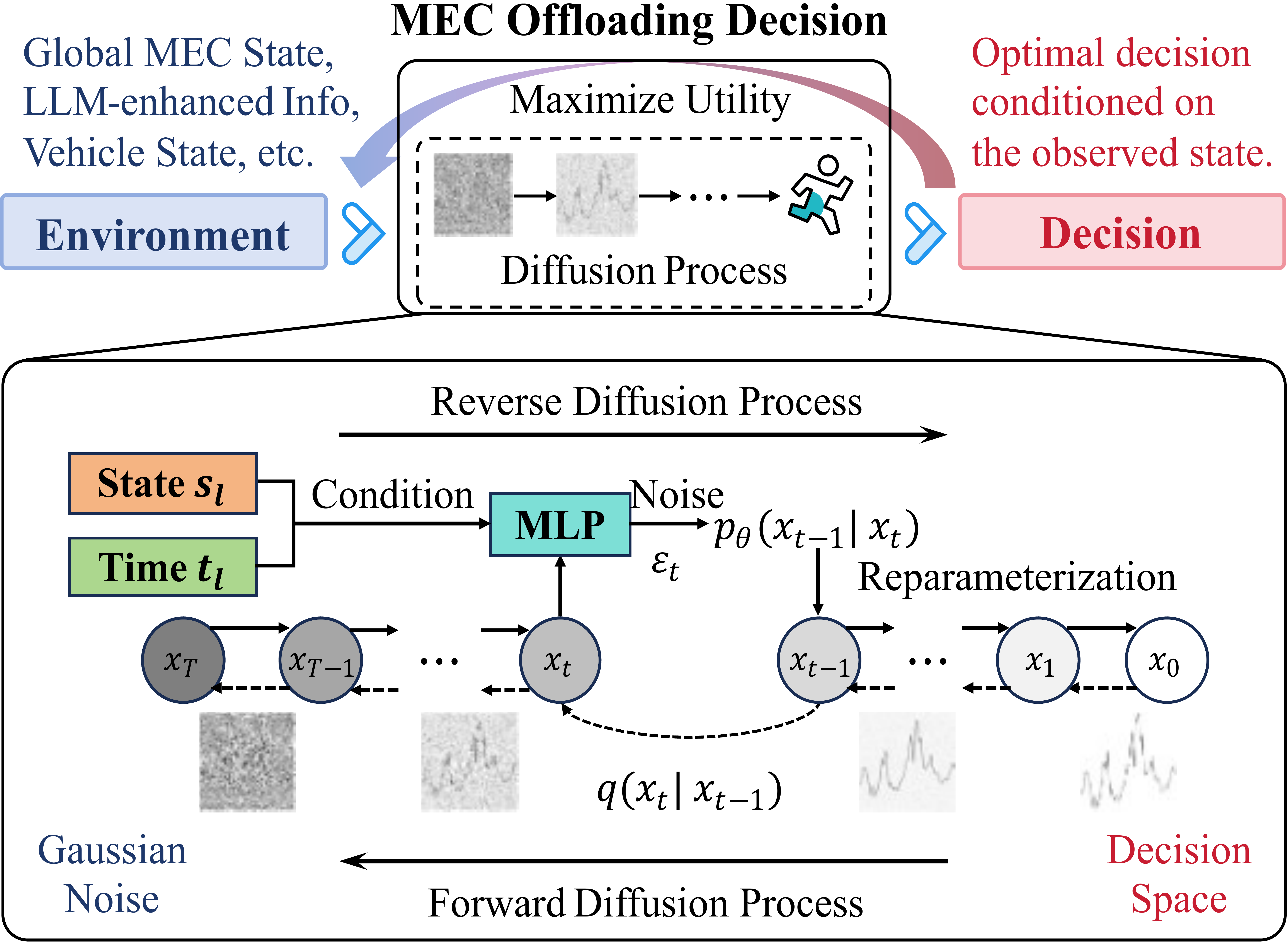}
    \vspace{-2mm}
    \caption{Architecture of the diffusion-based policy network for high-dimensional MEC offloading decisions.}
    \vspace{-2mm}
    \label{fig:d2sac}
\end{figure}}

\subsection{Diffusion-based DRL Network}
Although the LLM-enhanced observation module provides confidence-aware latent resource representations, the low-level MEC controller must still navigate a complex decision space comprising heterogeneous execution modes and a dynamically varying set of candidate vehicles. Conventional deterministic policies offer limited exploration and may converge to local optima in such combinatorial decision spaces. To address this challenge, we develop a diffusion-based DRL network that employs a conditional generative policy for offloading decisions. By progressively denoising random samples conditioned on the enhanced environmental state, the proposed policy can model diverse action distributions and improve exploration in dynamic vehicular environments.

\subsubsection{Conditional Reverse Diffusion Architecture}
\label{sec:conditional_diffusion}
As illustrated in Fig.~\ref{fig:d2sac}, the diffusion-based actor models the offloading policy as a conditional generative process. Unlike conventional actor networks that directly map states to actions, the diffusion actor generates actions through iterative denoising, enabling it to represent complex multimodal action distributions. The denoising network jointly encodes the enhanced state, diffusion timestep, and noisy action. The timestep is encoded using sinusoidal embeddings, and the resulting features are processed by a multilayer perceptron (MLP) with the Mish activation function~\cite{Misra2020MishAS}. A $\tanh$ output layer constrains the reconstructed action to the feasible range. Specifically, given the enhanced low-level state $\tilde{s}_l$, the forward diffusion process gradually perturbs the original action representation $\mathbf{x}_0$ by adding Gaussian noise over $T$ diffusion steps~\cite{10555}:
\begin{equation}
q\left(\mathbf{x}_t \mid \mathbf{x}_{t-1}\right)
=
\mathcal{N}\left(
\sqrt{1-\beta_t}\,\mathbf{x}_{t-1},
\beta_t\mathbf{I}
\right),
\end{equation}
where $\beta_t$ denotes the variance scheduled at diffusion step $t$, and $\mathbf{x}_t$ represents the corresponding noisy action. After sufficiently many diffusion steps, the action distribution approaches a standard Gaussian distribution.

The reverse denoising process generates executable offloading actions from Gaussian noise conditioned on the enhanced state. The reverse transition is defined as
\begin{equation}
p_{\theta}\left(
\mathbf{x}_{t-1}
\mid
\mathbf{x}_t,\tilde{s}_l
\right)
=
\mathcal{N}\left(
\boldsymbol{\mu}_{\theta}
\left(
\mathbf{x}_t,t,\tilde{s}_l
\right),
\boldsymbol{\Sigma}_t
\right),
\end{equation}
where $\boldsymbol{\mu}_{\theta}(\cdot)$ is parameterized by the diffusion actor network, and $\boldsymbol{\Sigma}_t$ denotes the covariance at diffusion step $t$. Following the diffusion-policy parameterization in~\cite{wang2023diffusion}, the denoising network directly reconstructs the action representation rather than relying on a simple parametric policy distribution. By iteratively applying the reverse denoising process from $\mathbf{x}_T$ to $\mathbf{x}_0$, the actor generates the final offloading action:
\begin{equation}
a_l =
\pi_{\theta}\left(\tilde{s}_l\right).
\end{equation}

The conditional generation mechanism lets the policy explore multiple feasible actions from the same observed state. This capability is particularly valuable for MEC offloading, where several execution modes and candidate vehicles may be available simultaneously. Consequently, the diffusion-based actor increases decision diversity and reduces the risk of premature convergence to a narrow set of actions, a limitation common in conventional deterministic policies.

\subsubsection{Asynchronous Cooperative Training Framework}

Jointly optimizing traffic signal control and MEC offloading requires coordinating policies operating at different temporal scales. To enable effective cooperation without forcing both controllers to share a common update frequency, we retain an asynchronous hierarchical training architecture. Specifically, we train the high-level traffic signal controller with PPO, while the low-level MEC offloading controller uses Diff-SAC, inspired by the diffusion-based reinforcement learning framework in~\cite{du2024diffusion, li2025generative}. Diff-SAC combines the sample-efficient actor--critic learning of SAC with the expressive conditional generation of diffusion models, enabling the policy to represent complex, multimodal offloading action distributions.

For the high-level controller, the PPO agent updates the traffic signal policy using the collected trajectories. To reduce variance in policy-gradient estimates and improve credit assignment for the delayed effects of traffic signal actions, we use Generalized Advantage Estimation (GAE) to compute the advantage estimate $\hat{A}_t$~\cite{DBLP:journals/corr/SchulmanMLJA15}. The policy is then optimized using the clipped PPO objective:
\begin{equation}
\mathcal{L}_{\mathrm{PPO}}
=
\mathbb{E}\left[
\min\left(
r_t(\theta)\hat{A}_t,
\operatorname{clip}\left(
r_t(\theta),1-\epsilon,1+\epsilon
\right)\hat{A}_t
\right)
\right],
\end{equation}
where $r_t(\theta)$ is the probability ratio between current and previous policies, and $\hat{A}_t$ is the GAE-based advantage estimate.

For the low-level MEC controller, the diffusion actor is optimized using feedback from the critic networks. Given the enhanced state $\tilde{s}_l$ and the generated offloading action $a_l$, the critic evaluates the corresponding state-action pair as
\begin{equation}
Q_{\phi}\left(
\tilde{s}_l,
a_l
\right),
\end{equation}
and provides the learning signal used to update the diffusion policy. The target critic networks are updated through soft parameter updates to enhance training stability.

During training, the two policies coordinate through their interactions with the shared environment. The high-level controller alters vehicle mobility patterns and, consequently, the availability of computing opportunities, while the low-level controller adapts its offloading strategy to the resulting traffic and resource states. Before each low-level decision, the LLM-enhanced observation module augments the state with confidence-aware resource estimates but does not participate in policy optimization. This asynchronous cooperative learning process enables JO-LEHD to coordinate traffic regulation and computation offloading while supporting stable learning across distinct temporal scales and under partial observability.

\begin{table}[tb]
    \centering
    \vspace{-3mm}
    \caption{\textcolor{black}{Key simulation parameters. Underlined values denote the default settings when multiple configurations are considered.}}
    \vspace{-3mm}
    \label{tab:setup}
    \footnotesize
    \begin{tabular}{lc}
    \toprule
    \textbf{Parameter} & \textbf{Value or Range} \\
    \midrule
    Traffic topology
    & $2\times2$ \\
    Number of intersections/MECs    & $4$ \\
    Road segment length    & $200$ m \\
    Communication range    & $100$ m \\
    Vehicle speed    & $15$--$20$ m/s \\
    Traffic density multiplier    & $0.5$, $\underline{1.0}$, $1.5$, $2.0$, $3.0$ \\
    MEC computing capacity    & $2$, $\underline{4}$, $6$, $8$ GHz \\
    Vehicular computing capacity    & $1.2$, $\underline{1.8}$, $2.4$, $3.0$ GHz \\
    Task generation rate    & $0.15$, $0.25$, $\underline{0.35}$, $0.45$ \\
    Task data size    & $1$--$3$ Mbits \\
    Task intensity    & $1000$ cycles/bit \\
    Cloud recovery delay    & $5$ s \\
    Vehicle observability probability    & $1.0$, $\underline{0.8}$, $0.5$, $0.2$ \\
    Physical simulation step    & $0.1$ s \\
    Offloading decision interval    & $1$ s \\
    TSC decision interval    & $2$ s \\
    Minimum green time    & $12$ s \\
    Simulation horizon    & $3000$ s \\
    Training episodes    & $200$ \\
    \bottomrule
    \vspace{-3mm}
    \end{tabular}
    \end{table}

\section{Evaluation} 
\label{Eva}
We evaluate JO-LEHD using an integrated traffic-computing simulation platform. The experiments assess overall performance, component-wise ablations, convergence behavior, sensitivity to varying system conditions, and the spatial distribution of available vehicular computing resources.

\subsection{Experimental Setup}
We evaluate JO-LEHD using an integrated traffic-computing simulator that jointly models microscopic vehicle mobility, traffic signal evolution, MEC task processing, and mobility-induced service interruptions. The default experiments are conducted on a $2 \times 2$ grid comprising four intersections. Each intersection has an MEC server, and adjacent MEC servers are connected through wired backhaul links. Each road segment is $200$~m long and supports bidirectional traffic. Vehicles follow predefined routes, with target speeds uniformly sampled between $15$ and $20$~m/s. Stochastic vehicle arrivals and adjustable traffic-density multipliers represent dynamic traffic conditions.

Each computation task can run on the local MEC server, a neighboring MEC server, an available vehicle, or the remote cloud. Vehicles within communication range provide opportunistic computing resources. If a vehicle leaves the coverage area before completing its assigned task, the execution is considered a mobility-induced failure and incurs an additional cloud-recovery delay.

The degree of partial observability is controlled by the vehicle observability probability $p_{\mathrm{obs}}$. The ground-truth available computing capacity of a vehicle is directly observable with probability $p_{\mathrm{obs}}$; otherwise, only privacy-preserving contextual information is available. For vehicles whose computing capacity is not directly observable, the LLM-enhanced observation module estimates the available computing capacity $\hat{f}_{k}^{\mathrm{ava}}$ and its associated confidence score $q_k$. Thus, $p_{\mathrm{obs}}=1$ corresponds to full observability, whereas lower values of $p_{\mathrm{obs}}$ indicate that a larger proportion of vehicle-side resource information is unavailable.

The hierarchical policies are trained in the simulator for $200$ episodes before deployment and subsequently perform online inference without gradient-based updates. The high-level TSC policy is trained using PPO, whereas the low-level MEC policy employs Diff-SAC. During deployment, variations in traffic conditions and computational workloads are reflected in the observed states, leading the policies to select different actions under a fixed reward formulation. However, the predefined reward weights determine the relative priority assigned to transportation efficiency and computation performance. Changing this trade-off therefore requires training the policies using the corresponding weight configuration.

\subsection{Baselines and Metrics}
We compare JO-LEHD with four representative DRL baselines under decoupled control, where fixed rules govern TSC, and each DRL agent optimizes MEC offloading. The TSC strategies are \textbf{Fixed-12s} and \textbf{Fixed-24s}, which use symmetric cycles with green times of $12$ and $24$~s per phase, respectively, and \textbf{Main-Priority}, which assigns $24$~s to the North--South direction and $12$~s to the East--West direction.

\textbf{PPO~\cite{schulman2017proximal}:} PPO is an on-policy actor--critic algorithm that parameterizes a Gaussian stochastic policy. Its clipped surrogate objective constrains policy updates and improves training stability for continuous offloading decisions.

\textbf{DDPG~\cite{lillicrap2019continuouscontroldeepreinforcement}:} DDPG is an off-policy actor--critic algorithm in which an MLP-based actor produces deterministic offloading actions through a scaled hyperbolic tangent mapping. A random-action warm-up phase populates the replay buffer before gradient updates, reducing early-stage instability.

\textbf{D2TD3~\cite{sun2025generative}:} D2TD3 integrates a conditional reverse-diffusion policy into the TD3 architecture. It progressively transforms Gaussian noise into continuous actions through iterative denoising and uses twin critics to improve exploration and decision stability.

\textbf{TMARL~\cite{chen2024transformer}:} TMARL is a scalable multi-agent RL framework that uses a shared Transformer encoder to process dynamic, variable-length states. Its self-attention mechanism aggregates global information to support decision-making under changing network topologies.

\textbf{\textcolor{black}{JO-DHD}~\cite{11661109}:} JO-DHD is our conference-version hierarchical DRL framework for joint traffic signal control and MEC offloading. It combines a high-level PPO traffic controller with a low-level diffusion-based offloading policy operating at different temporal scales. Unlike JO-LEHD, JO-DHD assumes fully observable vehicular computing resources and does not perform LLM-enhanced latent resource inference.

We use two primary performance metrics: \textbf{Average Vehicle Waiting Time ($W$)} and \textbf{Average Task Offloading Latency ($L$)}, which measure transportation and computing-service efficiency, respectively. \textcolor{black}{To evaluate these competing objectives jointly, we adopt a baseline-normalized weighted-sum metric based on the simple additive weighting method~\cite{kaliszewski2016simple,kaddani2017weighted}.} The two cost metrics are normalized relative to a reference baseline and combined as
\begin{equation}
\mathrm{Score}
=
100\left(
1
+
\alpha\frac{W_{\mathrm{base}}-W}{W_{\mathrm{base}}}
+
\beta\frac{L_{\mathrm{base}}-L}{L_{\mathrm{base}}}
\right),
\end{equation}
where $W_{\mathrm{base}}$ and $L_{\mathrm{base}}$ are the reference baseline waiting time and offloading latency, respectively. The weights $\alpha$ and $\beta$ determine the relative importance of the two objectives and satisfy $\alpha+\beta=1$. We set $\alpha=\beta=0.5$ in all experiments to weight both objectives equally. The reference baseline therefore has a score of $100$, and a higher score indicates a greater weighted improvement over the baseline.

\begin{table}[t]
    \centering
    \caption{Performance Comparison with Baselines.}
    \label{tab:comparison}
    \vspace{-2mm}
    \setlength{\tabcolsep}{3.5pt}
    \footnotesize
    \begin{tabular}{@{}ccccc@{}}
    \toprule
    \textbf{Algorithm} & \textbf{TSC Strategy} & \textbf{$W$(s)} & \textbf{$L$(s)} & \textbf{Score} \\
    \midrule
    \multirow{3}{*}{PPO}
    & Fixed-12s     & 8.52  & 116.70 & 85.62 \\
    & Fixed-24s     & 12.71 & 263.64 & -20.02 \\
    & Main-Priority & 13.51 & 153.80 & 35.87 \\
    \midrule
    
    \multirow{3}{*}{DDPG}
    & Fixed-12s     & 8.52  & 231.41 & 22.35 \\
    & Fixed-24s     & 12.71 & 187.44 & 22.01 \\
    & Main-Priority & 13.51 & 106.48 & 61.98 \\
    \midrule
    
    \multirow{3}{*}{TMARL}
    & Fixed-12s     & 8.52  & 250.19 & 11.99 \\
    & Fixed-24s     & 12.71 & 66.47  & 88.74 \\
    & Main-Priority & 13.51 & 123.02 & 52.85 \\
    \midrule
    
    \multirow{3}{*}{D2TD3}
    & \textbf{Fixed-12s (Base)} & \textbf{8.52} & \textbf{90.64} & \textbf{100.00} \\
    & Fixed-24s                 & 12.71         & 73.51          & 84.86 \\
    & Main-Priority             & 13.51         & 104.63         & 63.00 \\
    \midrule
    
    JO-DHD
    & Joint Opt. & 8.69 & 71.07 & 109.80 \\
    \midrule
    
    \textbf{\textcolor{black}{JO-LEHD}}
    & \textbf{Joint Opt.} & \textbf{7.89} & \textbf{7.71} & \textbf{149.44} \\
    \midrule
    
    \textbf{Imp.}
    & -- & \textbf{+7.39\%} & \textbf{+91.49\%} & \textbf{+49.44\%} \\
    \bottomrule
    \end{tabular}
    \vspace{-3mm}
    \end{table}

\subsection{Overall Performance}
\label{sec:overall_performance}
\textcolor{black}{We compare JO-LEHD with the baselines to assess its ability to reduce vehicle waiting time and task offloading latency jointly. Table~\ref{tab:comparison} presents the results under the default system configuration, demonstrating the combined effects of joint TSC-MEC optimization, diffusion-based offloading, and LLM-enhanced environmental observation.}

\textcolor{black}{The decoupled baselines are highly sensitive to the predefined TSC strategy. Although Fixed-12s generally produces low vehicle waiting times, offloading latency varies substantially across DRL policies. Fixed-24s and Main-Priority further alter vehicle dwell times and vehicular resource availability, causing large variations in the composite score. For example, PPO scores range from $-20.02$ to $85.62$, while TMARL scores range from $11.99$ to $88.74$ across the fixed TSC strategies. These results show that optimizing offloading under static traffic control cannot consistently balance transportation and computation performance, highlighting the need for joint traffic-signal and computation-offloading control.}

\textcolor{black}{The results also demonstrate the effectiveness of diffusion-based policies for complex offloading decisions. Among the decoupled baselines, D2TD3 with Fixed-12s achieves the best overall performance, with $W=8.52$s, $L=90.64$s, and a normalized score of $100.00$. This result highlights the advantage of generative action modeling over conventional DRL policies under the same TSC configuration. By combining diffusion-based offloading with adaptive TSC, JO-DHD reduces offloading latency to $71.07$s and increases the score to $109.80$, despite a slight increase in waiting time to $8.69$s. These improvements demonstrate the benefit of jointly coordinating vehicle mobility and fine-grained offloading decisions.}

\textcolor{black}{Building on joint optimization and diffusion-based control, JO-LEHD incorporates LLM-enhanced environmental observation to infer latent vehicular resource states under partial observability. JO-LEHD achieves $W=7.89$s and $L=7.71$s, yielding the highest composite score of $149.44$. Compared with the D2TD3 baseline, JO-LEHD reduces average vehicle waiting time by $7.39\%$ and task offloading latency by $91.49\%$, improving the composite score by $49.44\%$. Compared with JO-DHD, it further reduces waiting time by $9.21\%$ and offloading latency by $89.15\%$. These simultaneous gains suggest that the enhanced observations provide more informative resource representations, enabling the diffusion policy to select and utilize dynamic vehicular computing resources more reliably.}

\textcolor{black}{Overall, joint TSC-MEC optimization reshapes vehicle dwell times and computing opportunities. The diffusion-based policy improves decision expressiveness in the dynamic offloading space, and LLM-enhanced observation mitigates incomplete resource information. Together, these components enable JO-LEHD to balance transportation efficiency and computing performance better.}

\begin{table}[t]
    \centering
    \vspace{-3mm}
    \caption{\textcolor{black}{Ablation Study of JO-LEHD Components}}
    \vspace{-3mm}
    \label{tab:ablation}
    \begin{tabular}{ccccc}
    \toprule
    \textbf{Algorithm} & \textbf{TSC Strategy} & \textbf{$W$ (s)} & \textbf{$L$ (s)} & \textbf{Score} \\
    \midrule
    Ours w/o Diffusion & Joint Opt. & 8.69 & 101.69 & 92.97 \\
    \midrule
    \multirow{3}{*}{Ours w/o TSC}
        & Fixed-12s     & 8.52  & 91.85  & 99.33 \\
        & Fixed-24s     & 12.71 & 108.17 & 65.69 \\
        & Main-Priority & 13.49 & 126.09 & 51.28 \\
    \midrule
    JO-DHD & Joint Opt. & 8.69 & 71.07 & 109.80 \\
    \midrule
    \textbf{JO-LEHD} & \textbf{Joint Opt.} & \textbf{7.89} & \textbf{7.71} & \textbf{149.44} \\
    \bottomrule
    \end{tabular}
    \vspace{-2mm}
    \end{table}

\begin{figure}[t]
\centering
\vspace{-2mm}
\includegraphics[width=0.82\linewidth]{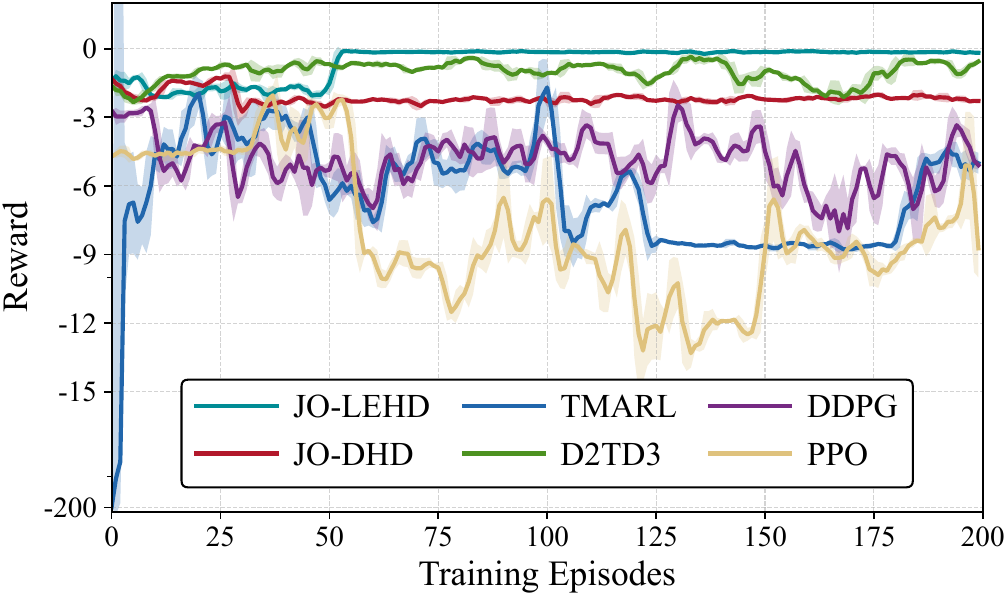}
\vspace{-2mm}
\caption{Convergence comparison of cumulative rewards during the training process.}
\vspace{-3mm}
\label{fig:convergence}
\end{figure}

\begin{figure}[t]
    \centering
    \vspace{-2mm}
    \includegraphics[width=0.98\linewidth]{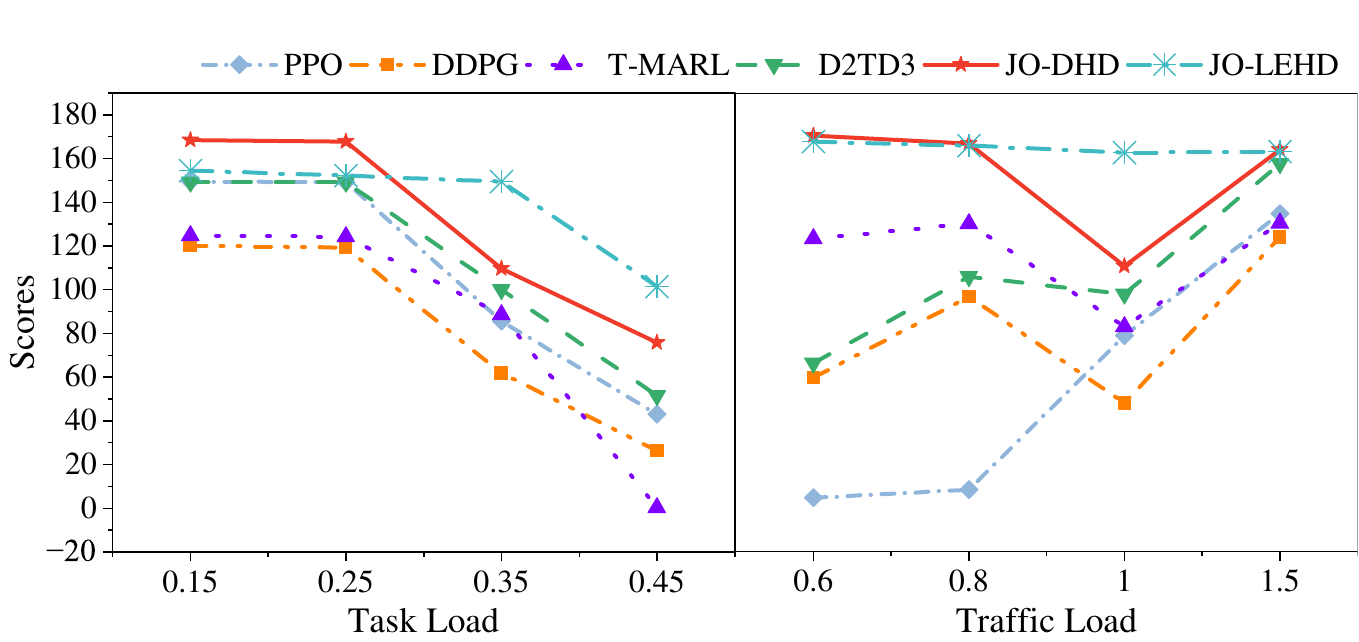}
    \vspace{-2mm}
    \caption{Performance robustness against varying environmental dynamics: impact of task generation load, and impact of traffic density.}
    \vspace{-2mm}
    \label{fig:load_sensitivity}
    \end{figure}

\begin{figure}[t]
    \centering
    \vspace{-2mm}
    \includegraphics[width=0.98\linewidth]{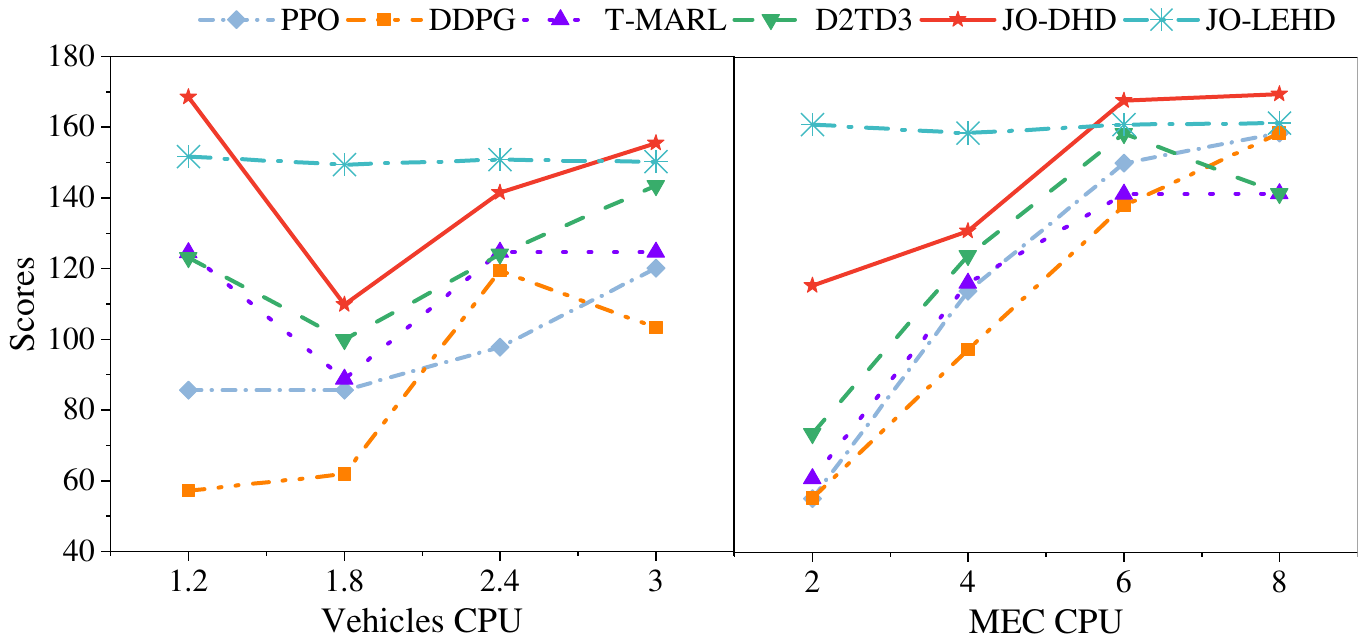}
    \vspace{-2mm}
    \caption{\textcolor{black}{Performance robustness against varying environmental dynamics: impact of task generation load, and impact of traffic density.}}
    \vspace{-3mm}
    \label{fig:computing_sensitivity}
    \end{figure}

\subsection{Ablation and Convergence Analysis}
\label{sec:ablation_convergence}
We conduct ablation experiments to quantify the contributions of three key JO-LEHD components: joint TSC-MEC optimization, the diffusion-based policy, and LLM-enhanced environmental observation. Each variant removes one component while keeping all other architectural and experimental settings unchanged. Table~\ref{tab:ablation} summarizes the results.

Removing the diffusion-based policy substantially degrades performance. The \textit{w/o Diffusion} variant increases task offloading latency from $7.71$s to $101.69$s and decreases the composite score from $149.44$ to $92.97$. These results indicate that conventional policy models are less effective in the dynamic, high-dimensional offloading space, whereas the diffusion-based policy offers greater action-space expressiveness and supports more effective resource selection. The \textit{w/o TSC} variants further demonstrate the importance of adaptive traffic control. Replacing joint traffic signal optimization with fixed configurations reduces the scores to $99.33$, $65.69$, and $51.28$ under Fixed-12s, Fixed-24s, and Main-Priority, respectively. This wide performance variation indicates that static TSC cannot consistently create favorable mobility conditions for computation offloading. In contrast, JO-LEHD jointly adapts traffic signals and offloading decisions, coordinating vehicle dwell times and computing-resource availability according to the current system state. To assess the contribution of LLM-enhanced environmental observation, we use JO-DHD as the \textit{w/o LLM} variant. This variant retains joint optimization and diffusion-based offloading but omits latent resource inference. Without the LLM-enhanced observation module, offloading latency increases from $7.71$s to $71.07$s, while the composite score decreases from $149.44$ to $109.80$. These results indicate that enhancing vehicular resource observations under partial observability provides the diffusion policy with more informative inputs and improves the utilization of dynamically available computing resources.

Fig.~\ref{fig:convergence} compares the training behavior of JO-LEHD and the baselines under the same $200$-episode training budget. After the initial training stage, JO-LEHD quickly reaches a high-reward region and remains relatively stable. JO-DHD and D2TD3 also achieve competitive rewards, whereas PPO, DDPG, and TMARL converge to lower rewards or exhibit larger fluctuations. These results show that JO-LEHD supports stable learning within a limited training budget by integrating enhanced observation, joint optimization, and diffusion-based policy modeling.

Overall, the ablation results confirm that the three components serve complementary functions. Joint TSC-MEC optimization creates favorable mobility and service conditions, the diffusion-based policy improves decision-making in the dynamic offloading space, and LLM-enhanced observation mitigates incomplete vehicular resource information. Removing any component degrades overall system performance.

\begin{figure}[tb]
    \centering
    \vspace{-2mm}
    \includegraphics[width=0.88\linewidth]{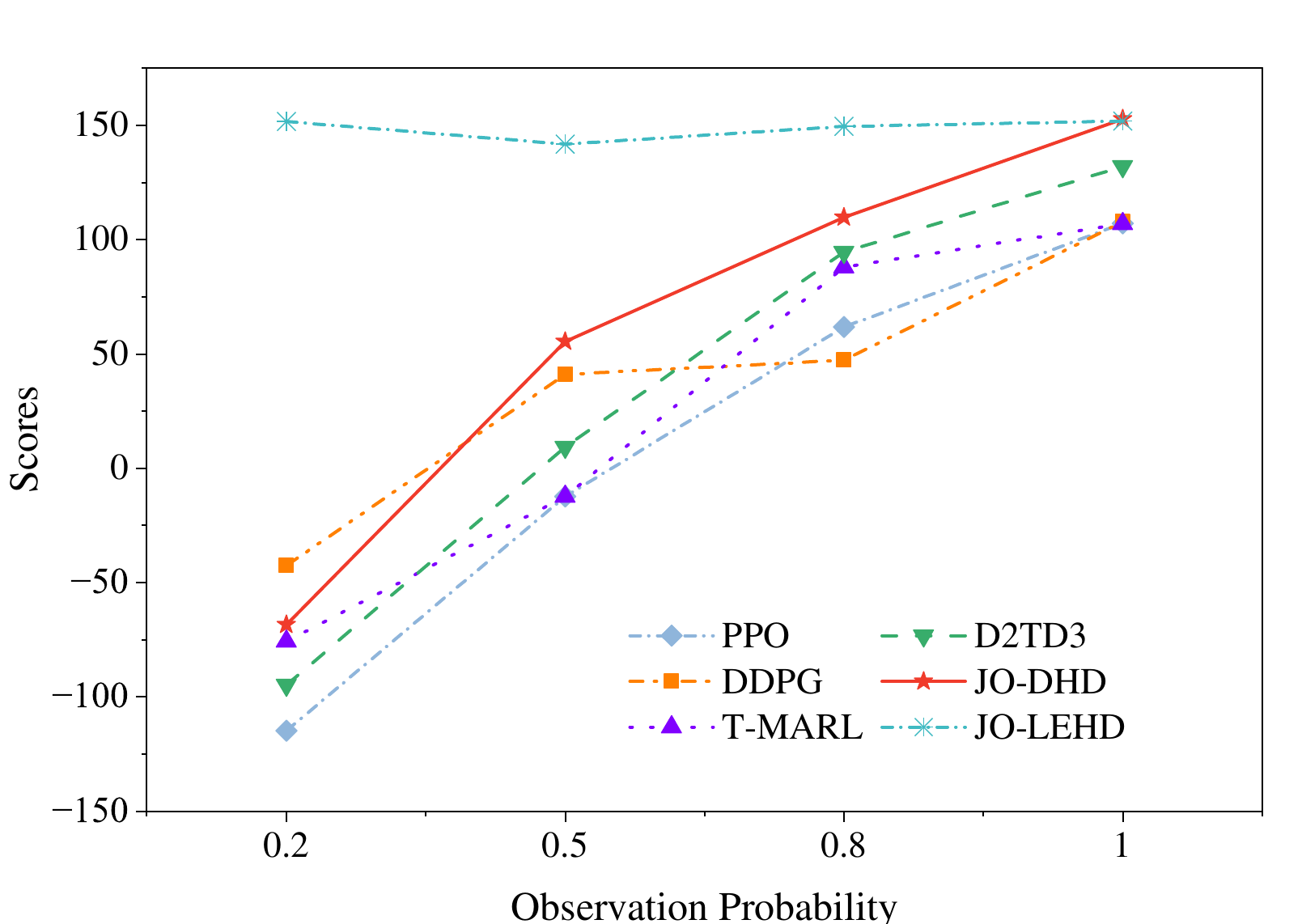}
    \vspace{-2mm}
    \caption{\textcolor{black}{Performance robustness under different vehicle observation probabilities.}}
    \label{fig:observation_sensitivity}
    \vspace{-2mm}
\end{figure}

\subsection{Sensitivity and Visualization Analysis}
\label{sec:sensitivity_visualization}
We further evaluate JO-LEHD's robustness under varying environmental dynamics, computing-resource configurations, and observation conditions. Beyond aggregate performance, we examine the mobility-computation trade-off and visualize the spatial distribution of effective vehicular computing resources to interpret the learned coordination mechanism.

Fig.~\ref{fig:load_sensitivity} compares the methods under varying task loads and traffic densities. As the task load increases, performance generally declines because additional computation requests intensify resource contention. However, JO-LEHD maintains comparatively high scores under heavy workloads, whereas several conventional baselines degrade substantially. JO-DHD performs well under light workloads, but JO-LEHD becomes more advantageous as contention increases. This trend indicates that enhanced resource observation is particularly valuable when the policy must distinguish among dynamically available computing resources under high demand.

The traffic-density results reveal a different trade-off. Increasing traffic load intensifies congestion while expanding the pool of potential vehicular computing resources. Consequently, system utility does not vary monotonically with traffic density. Conventional methods fluctuate considerably across operating conditions, indicating difficulty in balancing these competing effects. In contrast, JO-LEHD maintains relatively stable performance across the evaluated range, suggesting that it can exploit additional vehicular resources while adapting traffic regulation to limit the associated mobility cost.

We next examine the effect of heterogeneous computing capacities, as shown in Fig.~\ref{fig:computing_sensitivity}. Several baselines are highly sensitive to changes in onboard computing capacity, whereas JO-LEHD remains within a relatively narrow performance range, indicating limited dependence on a particular vehicular resource configuration. When vehicular resources are abundant, JO-DHD can occasionally achieve comparable or higher scores because the directly observable resources may already be sufficient for effective offloading. The marginal benefit of latent resource inference therefore decreases in such settings but becomes more pronounced when contention or incomplete information limits resource selection.

\begin{figure}[t]
    \centering
    \vspace{-2mm}
    \includegraphics[width=0.9\linewidth]{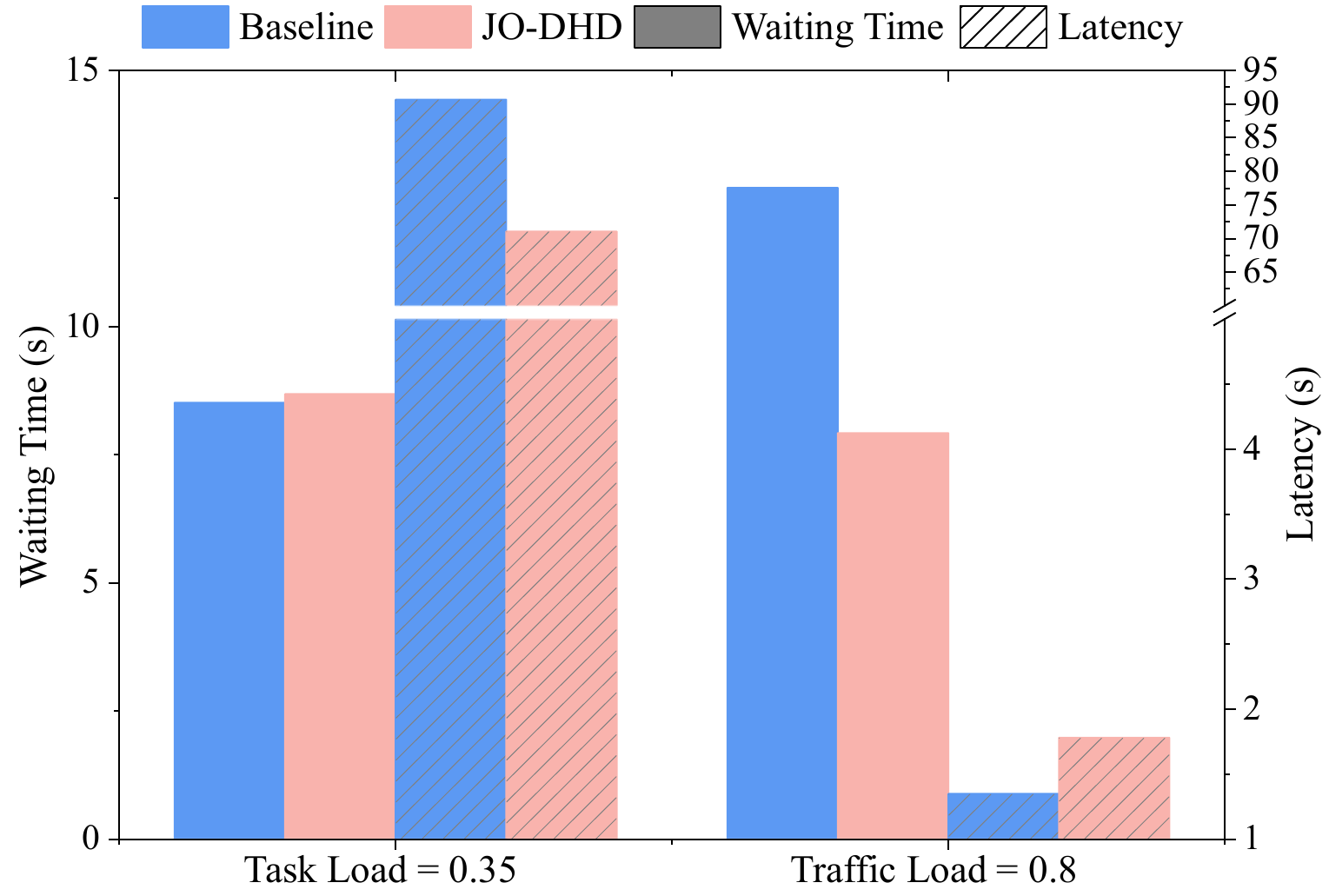}
    \vspace{-2mm}
    \caption{Micro-level trade-off analysis between TSC (Waiting Time) and MEC (Offloading Latency). The comparison highlights how JO-DHD dynamically sacrifices the non-critical metric to alleviate the system bottleneck under computation-intensive (left) and traffic-intensive (right) scenarios.}
    \label{fig:tradeoff}
    \vspace{-2mm}
\end{figure}

A similar trend emerges as MEC computing capacity varies. Increasing server frequency substantially improves performance in low-capacity settings, but the gains diminish once the primary computation bottleneck is alleviated. JO-LEHD maintains relatively stable utility across the evaluated MEC capacities, indicating that its performance does not depend on extensive infrastructure provisioning. These results suggest that the framework adapts effectively to heterogeneous edge-resource configurations and is less sensitive to additional capacity once sufficient computing resources are available.

JO-LEHD's robustness is particularly evident under partial observability. Fig.~\ref{fig:observation_sensitivity} varies the vehicle observability probability $p_{\mathrm{obs}}$ from $0.2$ to $1.0$, with lower values indicating that a larger proportion of vehicle-side computing states are unavailable to the controller. PPO, DDPG, TMARL, D2TD3, and JO-DHD performance degrades rapidly as $p_{\mathrm{obs}}$ decreases. When only a small fraction of resource states is directly observable, missing or inaccurate information impairs vehicle selection and increases offloading costs.

In contrast, JO-LEHD maintains consistently high scores across the entire observation range. Its advantage is most pronounced at low observation probabilities, where conventional methods degrade substantially while JO-LEHD remains relatively stable. This result highlights the value of LLM-enhanced environmental observation. When ground-truth computing states are unavailable, contextual information infers decision-relevant latent resource states and associated confidence scores, reducing the offloading policy's reliance on direct resource disclosure. As $p_{\mathrm{obs}}$ approaches $1$, the performance gap narrows because more complete resource information becomes directly available to all methods.

To clarify the coordination mechanism underlying the aggregate score, Fig.~\ref{fig:tradeoff} reports vehicle waiting time and task offloading latency under two representative stress conditions. Under the computation-intensive setting (Task Load $=0.35$), the joint controller accepts a marginal increase in waiting time to substantially reduce offloading latency. This behavior reflects a computation-oriented regime in which retaining resource-rich vehicles for longer service periods provides greater overall benefit. Conversely, under the traffic-intensive setting (Traffic Load $=0.8$), the controller prioritizes traffic efficiency, substantially reducing vehicle waiting time while accepting a limited change in offloading latency.

These results show that joint TSC-MEC control optimizes neither transportation nor computation in isolation; instead, it adapts the operating point to the dominant system bottleneck. JO-LEHD preserves this mobility-computation trade-off: its high-level traffic controller regulates vehicle mobility, while the enhanced low-level observation supports more effective resource selection under incomplete information.

\begin{figure}[t]
    \centering
    \vspace{-2mm}
    \includegraphics[width=0.86\linewidth]{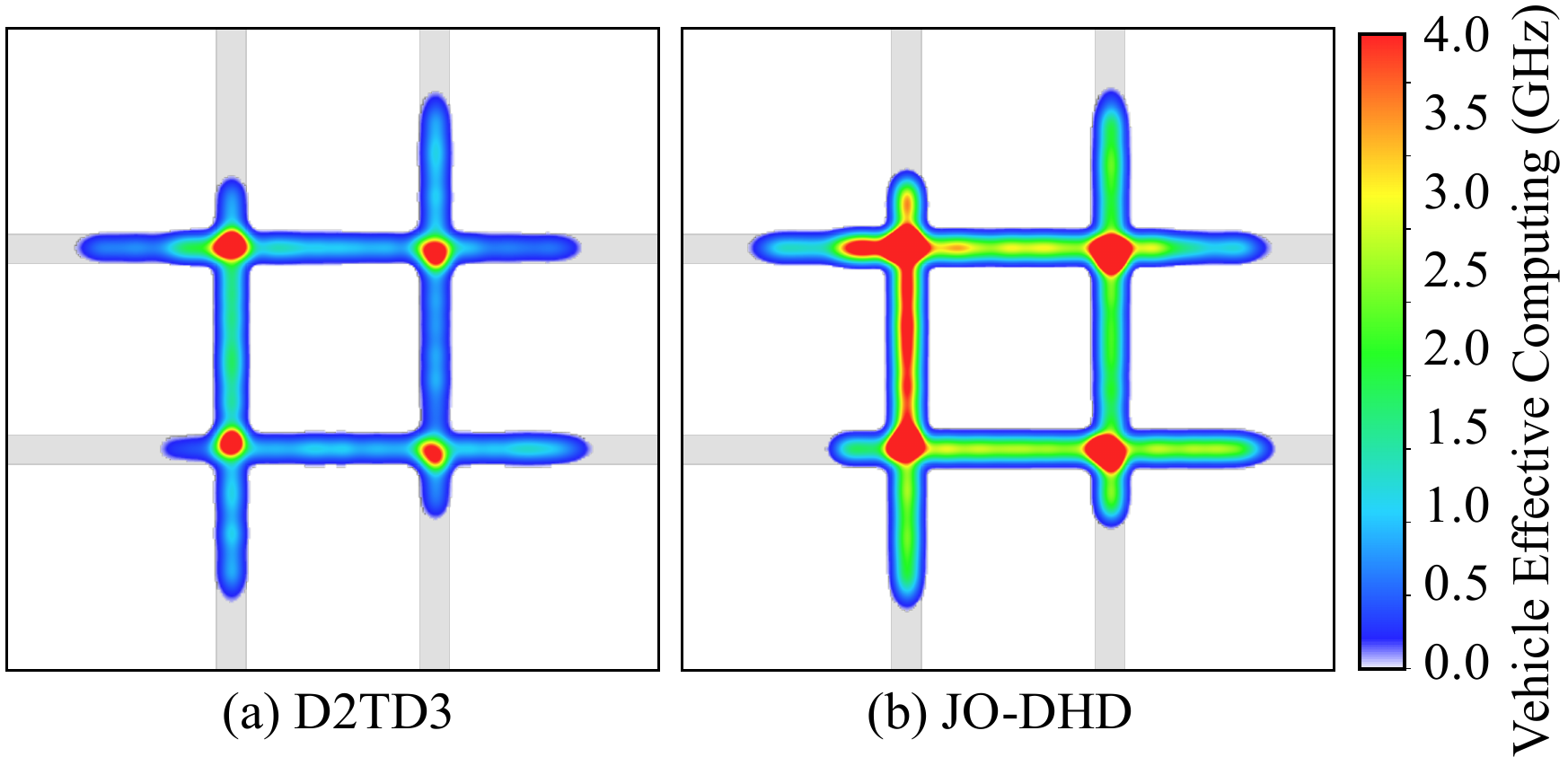}
    \vspace{-2mm}
    \caption{Visualization of the spatial distribution of effective computing capacity within the road network.}
    \label{fig:resource_heatmap}
    \vspace{-2mm}
\end{figure}

\begin{figure}[t]
    \centering
    \vspace{-2mm}
    \includegraphics[width=0.86\linewidth]{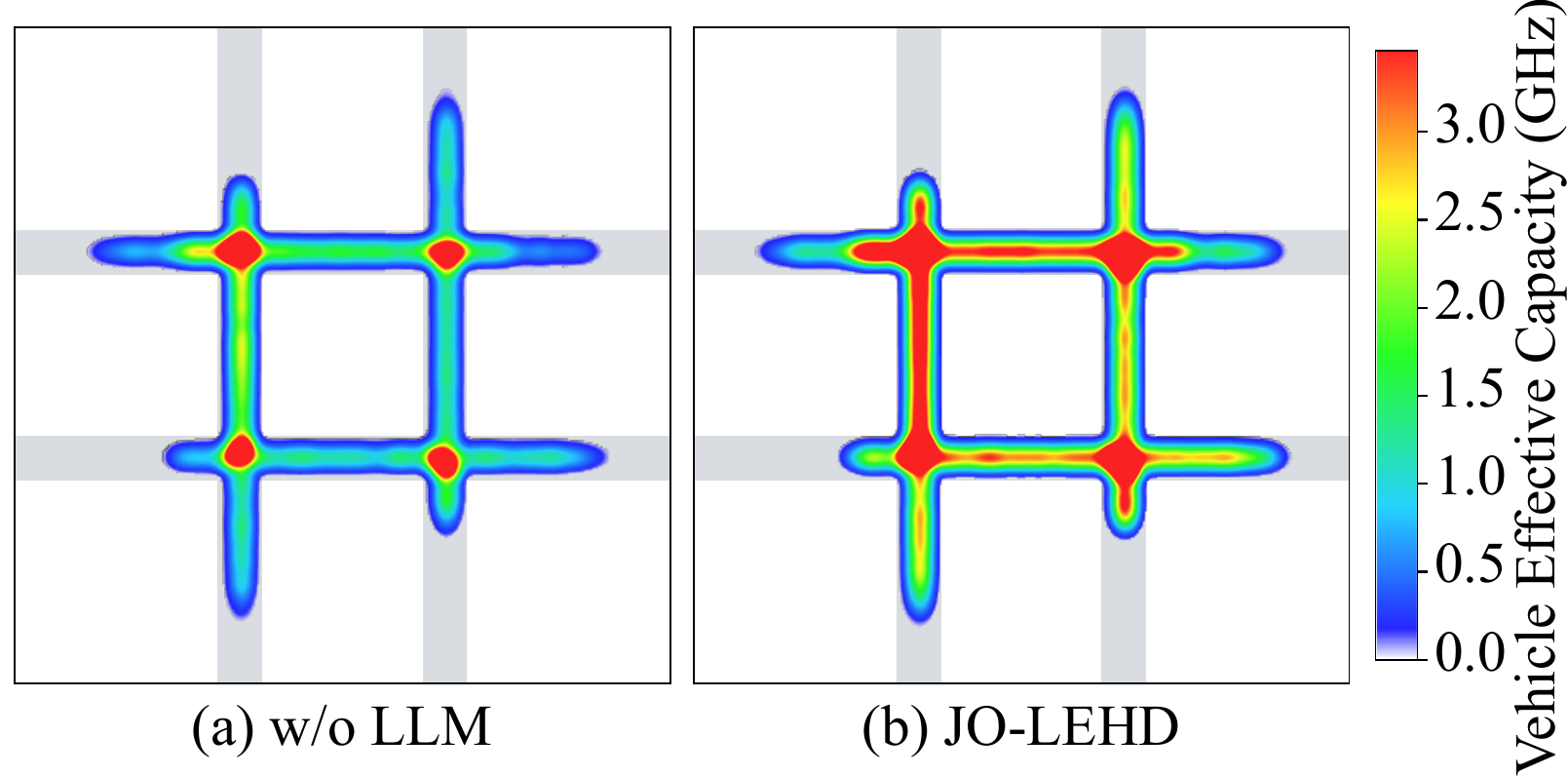}
    \vspace{-2mm}
    \caption{\textcolor{black}{Visualization of the spatial distribution of effective computing capacity under LLM-enhanced environmental observation.}}
    \label{fig:llm_heatmap}
    \vspace{-2mm}
\end{figure}

The spatial distribution of effective vehicular computing resources provides further insight into how active traffic regulation shapes computing opportunities. Fig.~\ref{fig:resource_heatmap} visualizes the effective computing capacity, defined as the aggregate vehicular computing power successfully used for task offloading. Under D2TD3 with fixed traffic control, high-capacity regions are sparse and concentrated near a few intersections. Potentially valuable vehicular resources may leave the communication range before they can be effectively utilized.

In comparison, JO-DHD creates denser and more spatially continuous computing hotspots around intersections and along connecting road segments. This pattern indicates that adaptive traffic control can reshape vehicle residence patterns and extend service opportunities. By adjusting signal phases according to mobility and computation conditions, the joint controller transforms transient vehicular resources into a more persistent local computing pool. This spatial resource formation helps explain the performance gains achieved through joint TSC-MEC coordination.

Fig.~\ref{fig:llm_heatmap} isolates the effect of LLM-enhanced environmental observation by comparing JO-LEHD with its \textit{w/o LLM} variant. Without latent resource inference, the effective computing-capacity distribution remains sparse because vehicles with unobserved computing states cannot be reliably evaluated or utilized. With the LLM-enhanced observation module, high-capacity regions become more continuous across intersections and road segments, indicating that the offloading policy can use a larger proportion of the available vehicular resources.

The LLM module does not create additional physical computing resources; rather, it improves the visibility and utilization of existing resources under partial observability. Combined with active traffic regulation, the enhanced observations enable JO-LEHD to preserve favorable computing opportunities and identify suitable vehicular resources within them. The sensitivity and visualization results thus demonstrate the complementary roles of the three components: joint TSC-MEC optimization reshapes the spatiotemporal availability of vehicular resources, LLM-enhanced observation infers otherwise unavailable decision-relevant information, and the diffusion-based policy uses the resulting dynamic resource pool for fine-grained offloading.


\section{\textcolor{black}{Related Work}}
\label{Related}

\textcolor{black}{The proposed framework draws on four research areas: vehicular MEC offloading, adaptive traffic signal control, generative reinforcement learning, and LLM-assisted decision-making under partial observability. Although prior studies have made substantial progress in each area, integrating them for joint control of mobility and computation remains limited.}

\textcolor{black}{
\subsection{Vehicular MEC Offloading}
Vehicular MEC leverages heterogeneous computing resources from roadside units, edge servers, and vehicles. Existing studies investigate mobility-aware offloading through online bandit optimization~\cite{bozorgchenani2021computation}, joint task offloading and resource allocation~\cite{nan2023joint}, task replication under unreliable connectivity~\cite{sun2020distributed}, and learning-based adaptation to heterogeneous tasks and resources~\cite{dai2023meta,hou2023hierarchical}. Other approaches exploit mobility information such as vehicle--RSU contact duration~\cite{zhao2023meson}, collaborative roadside--vehicular computing~\cite{xiao2022perception}, and on-demand perception with resource allocation~\cite{li2024demand}. Although these methods adapt offloading decisions to time-varying connectivity and resource availability, they generally treat vehicle mobility as an observed or predicted condition rather than a controllable variable. Thus, they cannot actively regulate vehicle dwell times or reshape the spatiotemporal availability of vehicular computing resources in response to computational demand.}

\textcolor{black}{\subsection{Traffic Signal Control}
Deep reinforcement learning has substantially advanced adaptive TSC. Representative methods include max-pressure control~\cite{wei2019presslight}, phase-competition modeling~\cite{zheng2019frap}, meta-RL for rapid adaptation~\cite{zang2020metalight}, and enhanced traffic-state representations~\cite{zhang2022expression}. Network-level coordination has also been explored using graph attention~\cite{wei2019colight}, spatiotemporal multi-agent RL~\cite{wang2020stmarl}, decentralized graph reinforcement learning~\cite{zhang2023learning}, and dynamic inter-agent cooperation~\cite{li2025efficient}. These methods primarily optimize transportation objectives, including queue length, waiting time, pressure, throughput, and travel time, while generally overlooking the computational value of retaining vehicles near intersections. Although signal timing directly affects vehicle residence times and communication opportunities, computational workloads rarely influence traffic regulation. TSC and MEC offloading therefore remain largely decoupled, without explicit coordination across their distinct temporal scales.}

\textcolor{black}{\subsection{Generative Reinforcement Learning}
Diffusion models offer expressive policy representations for complex, multimodal decision spaces. Diffuser~\cite{janner2022diffuser}, Diffusion-QL~\cite{wang2023diffusion}, and Decision Diffuser~\cite{ajay2023decisiondiffuser} formulate planning or control as conditional generative modeling. Subsequent studies extend diffusion policies to policy-gradient and online RL settings~\cite{li2024ddiffpg,ma2025efficient}, maximum-entropy exploration~\cite{dong2025maxent}, and behavior-regularized offline optimization~\cite{gao2025behavior}. These studies show that diffusion policies can represent diverse, high-utility actions more flexibly than conventional deterministic or unimodal policies. However, they primarily address a single decision process. Joint TSC-MEC optimization requires a structured control hierarchy: coarse-grained traffic regulation shapes vehicle residence patterns and resource availability, while fine-grained offloading continuously selects execution modes and serving vehicles from dynamic candidate sets. Generative decision-making must therefore integrate hierarchical, cross-timescale coordination rather than serve merely as a policy replacement.}

\textcolor{black}{\subsection{LLM-Assisted Decision-Making}
Partial observability is commonly addressed using recurrent representations or belief-state inference~\cite{ni2022recurrent,chen2022forbes,paischer2022helm,phan2023aerial}. More recently, researchers have applied LLMs to networking and control to exploit heterogeneous contextual information and prior knowledge. NetLLM~\cite{wu2024netllm} adapts pretrained LLMs to diverse networking tasks, LLMLight~\cite{lai2025llmlight} applies LLM reasoning to traffic signal control, and Confucius~\cite{wang2025confucius} uses multiple LLM agents to coordinate network-management workflows. Semantic-entropy-based uncertainty estimation~\cite{farquhar2024semantic} further highlights the importance of assessing the reliability of LLM-generated information. Although these studies show LLMs can extract decision-relevant information from heterogeneous observations, existing LLM-assisted networking methods do not infer unavailable vehicular computing states with confidence estimates for downstream joint traffic and offloading decisions. Such confidence information is essential in vehicular MEC because inaccurate resource estimates can directly affect task latency and serving-vehicle selection.}


\section{Conclusion}
\label{Conclu}

This paper investigated the joint optimization of traffic signal control and MEC offloading under dynamic mobility and partial vehicular resource observability. We proposed JO-LEHD, an LLM-enhanced hierarchical DRL framework that couples traffic regulation with computing-resource scheduling. The heterogeneous joint optimization mechanism allows signal decisions to reshape vehicle dwell times and computing opportunities, while the low-level offloading policy adapts to the resulting resource dynamics. To address privacy constraints and incomplete vehicle-side information, the LLM-enhanced observation module infers decision-relevant latent computing states from accessible contextual information and incorporates confidence estimates into the state representation. A conditional diffusion actor further enhances decision expressiveness in the dynamic, combinatorial offloading space. Experimental results show that JO-LEHD achieves an average vehicle waiting time of $7.89$s and an average task offloading latency of $7.71$s, improving the composite score by $49.44\%$ over the reference baseline. Ablation studies confirm the complementary benefits of joint TSC-MEC coordination, diffusion-based decision generation, and LLM-enhanced observation. JO-LEHD also maintains stable utility across varying traffic conditions, computational workloads, resource capacities, and vehicle observability levels. Its advantage is particularly pronounced when vehicle-side resource information is limited, demonstrating the value of confidence-aware latent resource inference. Spatial analyses further show that active traffic regulation converts transient vehicular resources into more persistent computing opportunities, while enhanced observation enables more of these resources to be utilized effectively.

Future work will extend JO-LEHD to larger urban traffic networks and explore decentralized graph-based coordination to reduce the complexity of city-scale control. We will also investigate more reliable and efficient latent resource inference through improved uncertainty calibration and lightweight observation enhancement for real-time deployment.

\bibliographystyle{IEEEtran}
\bibliography{Ref}

\end{document}